\documentclass[11pt]{article}
\usepackage[T1]{fontenc}
\usepackage{lmodern}
\usepackage[margin=1in]{geometry}
\usepackage{amsmath,amssymb,bm}
\usepackage{graphicx,booktabs}
\usepackage{microtype}
\usepackage[font=small,labelfont=bf]{caption}
\usepackage[numbers,sort&compress]{natbib}
\usepackage[hidelinks]{hyperref}
\AtBeginDocument{\def\selectlanguage#1{}}

\newcommand{\E}{\mathbb{E}}
\newcommand{\one}{\mathbf{1}}

\begin{document}
\title{Factor-splitting tensor trains for high-accuracy pricing of worst-of autocallables}
\author{Xiaotian Xu\textsuperscript{1}, Zihao Tang\textsuperscript{2}, Junpeng Hu\textsuperscript{2}\\[1ex]
{\small \textsuperscript{1}QuEST, Imperial College London, London, United Kingdom}\\
{\small \textsuperscript{2}UnitaryLab Quantum Technology Co., Ltd., Shanghai, China}}
\date{}

\maketitle

\begin{abstract}
We introduce a factor-splitting tensor-train (FS-TT) method that propagates the value function backwards in time entirely in tensor-train format. FS-TT splits the spatially discretised local volatility generator into one-dimensional terms and the square of a common-factor operator, and propagates each one-dimensional subproblem with its matrix exponential. The Hubbard--Stratonovich identity writes the common-factor propagator as a Gaussian average, and three-point Gauss--Hermite quadrature reduces this average to a sum of three separable propagators, which form a matrix product operator of rank at most three. At each observation date, the worst-of knock-out indicator acts as a rank-one mask, so the tensor-train ranks remain bounded throughout the solve. We benchmark FS-TT running on a single CPU core against an optimised GPU-based Euler Monte Carlo (MC) implementation for pricing the coupon leg of worst-of autocallables with two to five underlying assets under a one-factor local volatility model. The fitted convergence rate of FS-TT is 3.0 to 4.9 times that of GPU MC, and FS-TT becomes the faster method below model-based crossover relative errors of \(2.7\times10^{-4}\) to \(7.5\times10^{-4}\). In an independent confirmation at \(10^{-4}\) relative accuracy, FS-TT on one CPU core is 10.4 to 24.3 times faster than multilevel GPU MC\@. With Richardson extrapolation available to both methods, the fitted convergence rate of FS-TT is 3.0 to 13.7 times that of GPU MC, with model-based speedups of 19 to 58 at a relative error target of \(7\times10^{-5}\). A single solve also yields all first- and second-order spot Greeks, with fitted convergence rates 3.2 to 15.1 times those of GPU MC on a smooth local volatility surface.
\end{abstract}

\section{Introduction}
\label{sec:intro}

An autocallable is a structured product that redeems early, or is \emph{called}, as soon as its underlying assets meet a knock-out condition on one of a sequence of observation dates, and it then pays a coupon that accrues with the time elapsed. Financial institutions repeatedly price such products for daily valuation, finite-difference Greeks and scenario risk analysis, demanding both accuracy and efficiency. In particular, finite differences can amplify pricing errors through division by a small bump~\cite{glasserman_monte_2003}, with payoff discontinuities further destabilising Greek estimates for autocallables~\cite{alm_autocallables_2013}. Moreover, repeated pricing calls for Greeks and scenarios compound the computational cost~\cite{glau_low-rank_2020}. A pricing method for these products must therefore reach high accuracy within a short runtime. 

Monte Carlo (MC) simulation is one of the most widely used pricing methods in financial institutions~\cite{glasserman_monte_2003}. It readily accommodates path dependence and local volatility~\cite{dupire_pricing_1994,derman_riding_1994}, is straightforward to implement and lends itself naturally to GPU parallelisation. Its main limitation, however, is the high computational cost of achieving tight error tolerances. The sampling standard error decays as \(M^{-1/2}\) with the number of independent paths \(M\), requiring \(O(\varepsilon^{-2})\) paths to achieve a sampling error tolerance of \(\varepsilon\). Thus, a tenfold reduction in sampling error requires a hundredfold increase in computational cost at a fixed cost per path. Euler time discretisation introduces an additional source of error in the form of pricing bias~\cite{talay_tubaro_1990}. Controlling both sampling error and discretisation bias requires increasing the number of paths while refining the time grid, thereby increasing the cost per path and reducing the effective convergence rate with respect to total computational cost below \(1/2\).

A deterministic numerical solution of the pricing partial differential equation (PDE) is free from sampling error~\cite{duffy_finite_2006}. Such an approach usually discretises the asset-price domain into a spatial grid and the time domain into discrete steps, representing the value function at each time step as an \(n\)-dimensional tensor of nodal values for \(n\) underlying assets. Although discretisation errors decrease as the spatial and temporal resolutions increase, the associated computational cost grows rapidly with dimensionality. In particular, a full grid with \(N\) nodes per asset contains \(N^n\) unknowns at each time step. This exponential growth in computational complexity with dimensionality is commonly referred to as the curse of dimensionality~\cite{bellman_dynamic_1957}.
In higher-dimensional settings, the computational burden of resolving both spatial and temporal dimensions can thus outweigh the benefits of eliminating sampling error, rendering full-grid PDE methods less computationally efficient than MC\@. In practice, this scalability limitation effectively restricts conventional full-grid solvers to approximately three underlying assets~\cite{arenstein_full_2026}. 

Tensor networks alleviate the curse of dimensionality by exploiting low-rank structures. A type is called tensor train (TT)~\cite{oseledets_tensor_train_2011}, and it represents an \(n\)-dimensional tensor as a chain of low-dimensional cores, reducing the storage complexity from \(O(N^n)\) to \(O(nNR^2)\), where \(R\) is the maximum TT rank. Low-rank tensor methods are well established for high-dimensional PDEs~\cite{bachmayr_low-rank_2023} and have accelerated Bermudan option pricing~\cite{bayer_pricing_2021}, parametric option pricing~\cite{glau_low-rank_2020}, Fourier-based pricing and Greeks of multi-asset options~\cite{kastoryano_highly_2022,sakurai_tensor_2025}, binomial pricing of exotic options~\cite{damme_boosting_2025}, and full-grid solutions of multi-asset Black--Scholes PDEs~\cite{arenstein_full_2026}. For autocallable pricing, leveraging this computational advantage requires both the propagation between observation dates and the update at each observation date to operate directly in the TT format while controlling rank growth.

We introduce a factor-splitting tensor-train (FS-TT) method that meets this requirement by exploiting two separable structures. After spatial discretisation, the generator of a one-factor local volatility model splits into one-dimensional operators, one per asset, and half the square of a common-factor operator that carries all cross-asset coupling. Matrix exponentials advance the one-dimensional subproblems, each acting on a single TT core without changing the ranks. The Hubbard--Stratonovich identity~\cite{stratonovich_distribution_1957,hubbard_partition_1959} writes the exponential of the common-factor square as a Gaussian average of exponentials of the common-factor operator, which factorise across assets for each value of the Gaussian variable. Three-point Gauss--Hermite quadrature therefore yields a matrix product operator (MPO) of rank at most three. With TT rounding after each rank-increasing step, the propagation never leaves the TT format, which meets the first requirement. At an observation date, the worst-of knock-out indicator is the product of one barrier indicator per asset. This rank-one mask rescales each core without increasing the ranks, which meets the second requirement. Because FS-TT splits the spatially discretised generator itself, the grid spacing, the time step and the rounding tolerance control its accuracy, and the error decreases systematically under refinement, which also permits Richardson extrapolation~\cite{richardson_gaunt_1927}.

We investigate the runtime scaling of FS-TT on the coupon leg of a worst-of autocallable with twelve monthly observation dates and two to five assets under a one-factor local volatility model. FS-TT is benchmarked on a single CPU core against optimised GPU Euler MC implemented using fused Triton kernels~\cite{tillet_triton_2019}. Without extrapolation, the fitted FS-TT convergence rates range from \(\alpha=1.07\) to \(1.52\), exceeding the GPU Euler convergence rates by factors of \(3.0\) to \(4.9\). FS-TT consequently outperforms MC below model-based crossover relative errors ranging from \(2.7\times10^{-4}\) to \(7.5\times10^{-4}\), with speedups increasing as the target error tightens, reaching \(6.6\) to \(157\) at \(10^{-4}\). Richardson extrapolation brings the lowest FS-TT error scores to within 5\% of the uncertainty allowance of the reference price, where reference error dominates; at \(7\times10^{-5}\), FS-TT achieves speedups of \(19\) to \(58\). In an independent confirmation, with configurations fixed on development data before the independent reference was generated, both methods achieve \(10^{-4}\) relative accuracy, with single-core FS-TT outperforming multilevel GPU MC~\cite{giles_multilevel_2008,lemaire_pages_2017} by factors of \(17.9\), \(10.4\), \(14.2\) and \(24.3\) for two to five assets, respectively. The advantage of FS-TT extends to the computation of Greeks: a single solve gives both the price and all first- and second-order spot Greeks. In our test case, the fitted convergence rates of FS-TT for Delta, Gamma, and cross Gamma range from \(1.05\) to \(6.41\), exceeding their GPU MC counterparts by factors of \(3.2\) to \(15.1\). In a benchmark with prescribed configurations and end-to-end timings on both devices, FS-TT consistently outperforms GPU MC across all three kinds of Greeks and all tested asset counts. For Gamma, the speedup ranges from \(14.8\times\) to \(103\times\) at a relative error target of \(7\times10^{-3}\).

Independently and concurrently, Lopez-Piqueres et al.~\cite{lopez-piqueres_functional_2026} developed functional tensor trains for high-order Greeks and exposure tails of multi-asset structured products. Both their method and our method exploit the separability of the dynamics given the common factor and the rank-one worst-of barrier indicator, but they construct the propagation operator differently. The main local volatility experiments of Ref.~\cite{lopez-piqueres_functional_2026} transform the coordinates and linearise the transformed drift at the start of each month to obtain a Gaussian approximation to the monthly transition. FS-TT instead builds its time-stepping operator from the spatially semi-discretised local volatility generator through Strang splitting~\cite{strang_difference_1968}, one-dimensional matrix exponentials and common-factor quadrature. The two approaches also differ in how the Greeks are computed. Ref.~\cite{lopez-piqueres_functional_2026} evaluates the Greeks by integrating derivatives of the first-step transition density against the stored continuation value, whereas FS-TT extracts the spot Greeks directly from neighbouring grid values of the time-zero solution (Section~\ref{sec:readout}).

The paper is organised as follows. Section~\ref{sec:model} defines the model and Section~\ref{sec:method} derives FS-TT\@. Section~\ref{sec:benchmark} sets out the benchmark protocol, and Section~\ref{sec:results} reports the results. Section~\ref{sec:discussion} discusses repeated valuation and extensions, and Section~\ref{sec:conclusion} presents the conclusion.

\section{Autocallable model}\label{sec:model}

As a benchmark, we price the coupon leg of a worst-of autocallable under a local volatility
model with one common Brownian factor. Other features of commercial autocallables, such as daily knock-in monitoring, step-down knock-out barriers, valuation after issue and multi-factor correlation, can be incorporated into FS-TT with the same building blocks.

The note has a notional of
\(\mathcal N=\mathrm{USD}\,1{,}000{,}000\), an annual coupon rate of
\(c=3.55\%\), and twelve monthly observation dates \(T_j\),
\(j=1,\ldots,12\). Times are measured from the valuation date using the Actual/365 convention.
Each payment date \(T_j^{\mathrm p}\) falls two calendar days after its
observation date, so \(T_j^{\mathrm p}=T_j+2/365\).

For asset \(i\), let \(u_i(t)=S_i(t)/S_i(0)\) denote its price relative to
its initial value, with \(S_i(0)=100\). The note redeems on the first
observation date \(T_j\) at which
\(\min_{1\le i\le n}u_i(T_j)\ge B_{\mathrm{KO}}=1.01\). The coupon leg
then pays the accrued coupon \(\mathcal N cT_j\) on \(T_j^{\mathrm p}\).
If the note survives all twelve observations, the coupon leg pays zero.
Appendix~\ref{app:model} gives the observation schedule and the synthetic
market inputs.

Under the risk-neutral measure, the asset prices follow
\begin{equation}
\frac{\mathrm{d}S_i(t)}{S_i(t)}
= \bigl(r(t)-q_i\bigr)\,\mathrm{d}t
+ \sigma_i(t,u_i(t))
  \left(\sqrt{1-b_i^2}\,\mathrm{d}W_i(t)
  + b_i\,\mathrm{d}W_0(t)\right),
\label{eq:sde}
\end{equation}
where \(W_0,W_1,\ldots,W_n\) are independent standard Brownian motions,
\(b_i\) is the loading of asset \(i\) on the common factor \(W_0\), and
\(q_i\) is its constant continuous dividend yield. The deterministic short rate \(r(t)\), equal to the instantaneous forward rate implied by the zero-rate curve, drives both the drift and the discounting. Each asset has its own local volatility surface
\(\sigma_i\), tabulated at fixed price-ratio and maturity nodes
(Appendix~\ref{app:model}). We call the volatility values at one tabulated
maturity a volatility column. At time \(t\), we use the column at the first
tabulated maturity at or after \(t\), interpolate linearly in \(u_i\), and
hold the volatility constant beyond the outermost price-ratio nodes.

Let \(V(t,\bm x)\) be the value of the coupon leg per unit notional,
conditional on the note not yet having been redeemed, in log-price coordinates
\(x_i=\log u_i\). Between observation dates, \(V\) satisfies
\begin{align}
\partial_t V + \mathcal L_t V - r(t)V &= 0, \label{eq:pde}\\
\mathcal L_t
&= \sum_{i=1}^{n}
   \left(r(t)-q_i-\tfrac12\sigma_i^2\right)\partial_i
 + \tfrac12\sum_{i,j=1}^{n}
   C_{ij}\sigma_i\sigma_j\,\partial_{ij}. \nonumber
\end{align}
Here \(\sigma_i=\sigma_i(t,e^{x_i})\),
\(\partial_i=\partial/\partial x_i\), and
\(\partial_{ij}=\partial^2/(\partial x_i\,\partial x_j)\).
The instantaneous correlation matrix has \(C_{ii}=1\) and
\(C_{ij}=b_i b_j\) for \(i\ne j\).

Define the knock-out indicator and the coupon discounted to its
observation date by
\[
I(\bm x)=\prod_{i=1}^{n}
  \one_{\{x_i\ge\log B_{\mathrm{KO}}\}},
\qquad
c_j=cT_j\exp\left(-\int_{T_j}^{T_j^{\mathrm p}}r(v)\,\mathrm{d}v\right).
\]
The observation update is
\begin{equation}
V(T_j^-,\bm x)
= \bigl(1-I(\bm x)\bigr)V(T_j^+,\bm x)+c_j I(\bm x),
\qquad
V(T_{12}^+,\bm x)=0.
\label{eq:event}
\end{equation}
At each observation, the coupon leg retains its continuation value if
the note survives and takes the discounted value of the accrued coupon
if the note redeems. The time-zero value in USD is
\(\mathcal N V(0,\bm 0)\).

\section{The FS-TT method}\label{sec:method}

In this section, we present the FS-TT method for solving Eqs.~\eqref{eq:pde} and~\eqref{eq:event}. A spatial grid and the corresponding discrete generator are first constructed. The value function is then propagated backwards in time between consecutive observation dates. The factor-splitting scheme is elaborated in this part. At each observation date, the knock-out condition is imposed, and the resulting sum is rounded with respect to a density-weighted norm. 
At the end of the section, we analyse the approximation errors and computational complexity.

\subsection{Spatial grid and generator}

FS-TT works on a spatial grid that covers the domain of interest. The grid nodes are equally spaced in a computational coordinate \(\xi\), with \(\xi_\nu=\nu h\) for integer \(\nu\), and are mapped to the log-price coordinate by \(x=g(\xi)=a\sinh(\xi/a)\), where \(a>0\) sets the stretch. The initial log price is the node at \(\xi=0\). For a non-negative grid index \(k\), we choose \(h=g^{-1}(\log B_{\mathrm{KO}})/(k+1/2)\). This choice places the knock-out barrier \(B_{\mathrm{KO}}\) halfway between adjacent grid nodes in the computational coordinate so that each cell lies entirely on one side of the barrier and its cell-averaged knock-out indicator is exactly zero or one. Under threefold refinement, \(k\mapsto 3k+1\), the barrier stays on the same cell face, which the coarse and refined grids share. This alignment eliminates errors associated with barrier displacement during refinement.

Centred first- and second-order differences in \(\xi\) yield the log-price difference operators \(D_1\) and \(D_2\) through the chain rule. Ghost nodes, which are auxiliary grid nodes located immediately outside the computational domain, are introduced to complete the centred difference stencils at the boundaries. At the lower boundary, the coupon-leg value tends to zero as knock-out becomes increasingly unlikely, so the ghost-node value is set to zero. At the upper boundary, the ghost node is assigned the value of the last grid node. The grid values are stored in TT format, \(V(\nu_1,\ldots,\nu_n)=G_1(\nu_1)\cdots G_n(\nu_n)\), where \(G_i(\nu_i)\) denotes the \(R_{i-1}\)-by-\(R_i\) matrix slice of the \(i\)th tensor core associated with node \(\nu_i\), with boundary ranks \(R_0=R_n=1\).

Within each time interval governed by a single volatility column, we define \(X_i=\operatorname{diag}(\sigma_i)D_1^{(i)}\), where the superscript \((i)\) indicates that the operator acts along the \(i\)th asset coordinate. The semi-discrete pricing operator $A(t)$ takes the form
\begin{align}
A(t) &= \sum_i \widetilde L_i
      +\tfrac12 Y^2
      +\sum_i\bigl(r(t)-q_i\bigr)D_1^{(i)}-r(t)\,\mathbb I, \label{eq:generator}\\
Y &= \sum_i b_i X_i,\qquad
\widetilde L_i =
\tfrac12\operatorname{diag}(\sigma_i^2)(D_2-D_1)^{(i)}
-\tfrac12 b_i^2 X_i^2, \nonumber
\end{align}
where \(\mathbb I\) denotes the identity operator. Expanding \(Y^2/2\) yields all mixed-derivative terms, together with a single-coordinate contribution \(b_i^2X_i^2/2\) along each asset dimension. Subtracting this contribution in \(\widetilde L_i\) ensures that the original one-dimensional operator is recovered. The resulting decomposition thus isolates the entire cross-asset coupling within the common-factor square.

\subsection{Common-factor propagation}

Time propagation requires the evaluation of the common-factor flow \(\exp(\tfrac12\theta Y^2)\). Since \(Y^2\) couples the asset coordinates, this flow cannot be applied directly to individual TT cores. Let \(Z\) be a standard normal random variable. The
Hubbard--Stratonovich identity~\cite{stratonovich_distribution_1957,hubbard_partition_1959},
together with the commutativity of operators acting on distinct asset
coordinates, yields
\begin{equation}
\exp\left(\tfrac12 \theta Y^2\right)
 = \E\left[\exp(\sqrt{\theta}ZY)\right]
 = \E\left[\bigotimes_{i=1}^n
 \exp(\sqrt{\theta}Z b_i X_i)\right].
\label{eq:hs}
\end{equation}
For each fixed realisation of \(Z\), the integrand factorises into a tensor product of one-dimensional propagators \(\exp(\sqrt{\theta}Zb_i X_i)\), each acting independently on the corresponding TT core. The asset coordinates thus decouple conditional on the common factor, reflecting the underlying one-factor structure of Eq.~\eqref{eq:sde}.

The three-point Gauss--Hermite quadrature rule for the standard normal
distribution has nodes \(z\in\{-\sqrt 3,0,\sqrt 3\}\) with weights
\(\omega_{\pm\sqrt 3}=1/6\) and \(\omega_0=2/3\). We therefore obtain the approximation
\begin{equation}
H_\theta = \sum_{z\in\{-\sqrt 3,0,\sqrt 3\}} \omega_z
\bigotimes_{i=1}^{n}\exp(\sqrt{\theta}\,z\, b_i X_i).
\label{eq:gh}
\end{equation}
The three-point rule integrates polynomials in \(Z\) of degree up to
five exactly, yielding a local quadrature error of
\(O(\theta^3)\), consistent with the local truncation error of Strang splitting. Each tensor-product term acts independently on the individual TT cores, and their weighted sum adopts an MPO representation of rank at most three. Since summing these terms may increase the solution ranks, we subsequently round the resulting TT\@.

For a backward time step from \(t+\Delta t\) to \(t\), define
\(\delta=\int_t^{t+\Delta t}r(v)\,\mathrm{d}v\) and
\(\delta_i=\delta-q_i\Delta t\). Let
\(L_\theta=\bigotimes_i\exp(\theta\widetilde L_i)\) denote the local
propagator and
\(\mathcal T=\bigotimes_i\exp(\tfrac12\delta_i D_1^{(i)})\)
the drift half-step. The middle ordering employs the symmetric
Strang splitting~\cite{strang_difference_1968}
\begin{equation}
V\leftarrow e^{-\delta}\mathcal T
L_{\Delta t/2}H_{\Delta t}L_{\Delta t/2}\mathcal T V.
\label{eq:middle}
\end{equation}
Alternatively, the outside ordering places the common-factor
half-steps on either side of the full local propagation,
\begin{equation}
V\leftarrow e^{-\delta}\mathcal E_{\Delta t/2}\mathcal T
L_{\Delta t}\mathcal T\mathcal E_{\Delta t/2}V,
\label{eq:outside}
\end{equation}
where \(\mathcal E_\theta=\exp(\tfrac12\theta Y^2)\) denotes the exact common-factor flow in Eq.~\eqref{eq:hs}. Within each block of constant time-step size and unchanged volatility column, consecutive half-flows \(\mathcal E_{\Delta t/2}\) are combined
into a single full flow \(\mathcal E_{\Delta t}\). The quadrature
approximation is then applied to the combined flows using
\(H_{\Delta t}\), with \(H_{\Delta t/2}\) used for the remaining
half-flows at the block endpoints. In both orderings, the time
grid is aligned with observation dates and volatility changes.

The one-dimensional subproblems admit solutions in terms of matrix exponentials. Dense matrix exponentials serve as a numerical benchmark, whereas sparse approximations are employed throughout the timing experiments. The sparse approximations compute the matrix exponentials via Taylor scaling and squaring, discard small entries, and store the resulting propagators in compressed sparse row (CSR) format. Twenty paired solves show that the price discrepancy between the sparse and dense implementations does not exceed \(10^{-12}\) times the reference price, indicating that sparse approximations introduce negligible numerical error. The rate-induced drift translation is approximated using a short Taylor expansion. Consequently, the choice of time-step size is governed primarily by the accuracy requirements of the operator splitting and common-factor quadrature.

\subsection{Observation update and density-weighted rounding}

Let \(\chi_\nu\) denote the fraction of spatial cell \(\nu\) lying above the barrier. Since knock-out occurs only when all assets simultaneously meet the barrier condition, the cell-averaged knock-out indicator admits the rank-one tensor representation \(I=\chi^{\otimes n}\). Pointwise multiplication by \(I\) thus reduces to a rescaling of the individual tensor core slices, preserving the tensor ranks of the original representation. Consequently, the observation update in Eq.~\eqref{eq:event} at observation \(j\) takes the form \(V-I\odot V+c_j I\), where \(\odot\) denotes pointwise multiplication.

To control rank growth due to tensor addition and rank-increasing propagation steps, we employ a weighted variant of TT rounding~\cite{oseledets_tensor_train_2011}. The weight function is defined as
\begin{equation}
w_t(x)=\max\left\{e^{-x^2/(2s_t^2)},\,10^{-8}\right\},\qquad
s_t=0.3\sqrt{\lambda_{\max}\max(t,10^{-4})}+0.02,
\label{eq:weight}
\end{equation}
where  \(x\) is the log-price coordinate of a single asset, \(t\) is measured in years and \(\lambda_{\max}\) denotes the largest eigenvalue of the correlation matrix \(C\). The weight is centred at the initial log price, with a width that adapts to the characteristic spread along the dominant correlated direction up to time \(t\). The numerical constants are chosen to reflect the volatility scale of the problem and are kept fixed across all experiments, thereby avoiding product-specific tuning.

Weighted rounding proceeds by scaling each core slice by \(\sqrt{w_t(x_\nu)}\), performing standard TT rounding in the Frobenius norm, and subsequently undoing the scaling. The forward sweep employs implicit Householder QR factorisations, while the backward sweep determines the retained ranks from the singular values of small triangular factors. For a prescribed relative tolerance \(\eta\), the absolute truncation error budget per bond is set to \(\eta\|\widetilde V\|_F/\sqrt{n-1}\), where \(\widetilde V\) denotes the weighted tensor. This budget controls the error of each rounding operation in the weighted norm, while the refinement screen described in Section~\ref{sec:benchmark} accounts for the cumulative impact of repeated rounding on the computed price.

\subsection{Read-out of Greeks}
\label{sec:readout}

The final TT represents the initial value function over the entire spatial grid, allowing the price and all first- and second-order spot Greeks to be extracted from a single backward solve. The Greeks are computed from the derivatives of \(V(0,\bm x)\) with respect to the current log prices at \(\bm x=\bm 0\). The initial fixings \(S_i(0)\), the absolute barrier levels, and the local volatility functions are all fixed. Because \(g'(0)=1\) and \(g''(0)=0\), the first and second derivatives with respect to \(\xi\) at the initial node equal those with respect to the log prices. Let \(V_{\bm 0}\) denote the grid value at this node, and let \(V_{\pm i}\) and \(V_{\pm i,\pm j}\) denote the neighbouring values obtained by shifting one grid step along one or two asset coordinates, respectively. Using the same centred finite-difference stencils as in the generator, we obtain
\begin{align}
\partial_i V&\approx\frac{V_{+i}-V_{-i}}{2h},\qquad
\partial_{ii}V\approx\frac{V_{+i}-2V_{\bm 0}+V_{-i}}{h^2},\nonumber\\
\partial_{ij}V&\approx\frac{V_{+i,+j}-V_{+i,-j}-V_{-i,+j}+V_{-i,-j}}{4h^2}\qquad(i\ne j).
\label{eq:stencils}
\end{align}
We report the cash Greeks in USD: cash Delta \(S_i\Delta_i=\mathcal N\partial_iV\), cash Gamma \(S_i^2\Gamma_{ii}=\mathcal N(\partial_{ii}V-\partial_iV)\), and cash cross Gamma \(S_iS_j\Gamma_{ij}=\mathcal N\partial_{ij}V\). The complete set of stencils requires only \(2n^2+1\) distinct grid values, each evaluated as a product of \(n\) TT core slices. Thus, the read-out requires neither additional backward solves nor an independent choice of bump size.

\subsection{Error and cost}

We first model the price error by the formal orders of the spatial and temporal discretisations. In space, centred differences are second-order consistent for smooth functions, and the barrier remains aligned with a cell face under refinement. We therefore adopt an \(O(h^2)\) model for the spatial price error. In time, Strang splitting and three-point quadrature yield second-order accuracy under suitable smoothness assumptions, motivating the choice of the formal order \(p=2\). On the \(k=1\) grids for two and three assets, temporal refinement yields empirical convergence orders ranging from \(1.75\) to \(2.62\). Pooling all valid refinement cases yields an empirical order of \(1.8\), which we use as an alternative extrapolation order for sensitivity analysis. The rounding tolerance is varied independently to assess the cumulative effect of TT truncation errors.

At fixed \(n\) and maturity, balancing the spatial and temporal discretisation errors gives \(h\sim\varepsilon^{1/2}\) and \(\Delta t\sim\varepsilon^{1/2}\). The sparse implementation applies a one-dimensional propagator at a cost linear in \(N\), provided that the number of retained entries per row remains bounded. TT rounding likewise has linear cost in \(N\) at bounded TT ranks. Under these conditions, the cost per time step is \(O(N)\). Since \(N\sim h^{-1}\) and the number of time steps scales as \(\Delta t^{-1}\), the total propagation cost scales as
\begin{equation}
h^{-1}\Delta t^{-1}\sim\varepsilon^{-1}.
\label{eq:cost}
\end{equation}

Empirical scaling tests support this cost model. On three-asset grids with 117 to 345 nodes per axis, we observe \(N\sim h^{-0.98}\). At a fixed time step, the measured cost per step scales as \(N^{1.03}\), with maximum TT ranks remaining between 11 and 12. Combining this per-step scaling with \(N\sim h^{-1}\) and the error balance above gives a propagation-cost exponent of \(1.02\), close to the theoretical value of unity in Eq.~\eqref{eq:cost}. A direct measurement under joint spatial and temporal refinement along the same error balance yields an exponent of \(0.99\).

Under the propagation-cost model above, the FS-TT discretisation error scales as \(t_{\mathrm{prop}}^{-1}\), where \(t_{\mathrm{prop}}\) denotes the propagation time. By comparison, for an MC estimator with fixed variance and cost per path, the sampling error scales as \(t_{\mathrm{run}}^{-1/2}\) in the runtime \(t_{\mathrm{run}}\). These theoretical scalings, however, concern different error components and do not directly characterise the error--runtime relationship of a complete pricing call. For FS-TT, the preceding cost model excludes propagator construction, which accounted for 18\% to 38\% of the total pricing time in these tests. Moreover, both the number of retained entries and the cost of constructing the matrix exponentials depend on the spatial grid and time step. Section~\ref{sec:results} therefore examines the empirical error--runtime relationship for complete pricing calls, accounting for these additional computational costs.

The same formal error orders also motivate Richardson extrapolation to improve pricing accuracy. Spatial Richardson extrapolation (RS)~\cite{richardson_gaunt_1927} combines two price estimates computed at a fixed time step on spatial grids whose spacings differ by a factor of three, using spatial order two. Combined spatial and temporal Richardson extrapolation (RST) first computes an RS price at each of two time-step sizes and then extrapolates the resulting prices using a temporal refinement ratio of two and order \(p=2\). For a coarse-to-fine refinement ratio \(r_{\mathrm{ref}}\) and error order \(p\), both extrapolation steps use the formula \((r_{\mathrm{ref}}^p V_{\mathrm{fine}}-V_{\mathrm{coarse}})/(r_{\mathrm{ref}}^p-1)\). RS applies to the Greeks with the same formula as for the price, because their spatial error is also of second order: the cash Greeks computed on three successively refined aligned grids show observed orders of \(1.95\) to \(2.06\) (Appendix~\ref{app:greeks}).

\section{Benchmark protocol}\label{sec:benchmark}

\subsection{Euler baseline and refinement screen}

The GPU baseline simulates the log-price form of Eq.~\eqref{eq:sde} using a fused Euler kernel implemented in Triton~\cite{tillet_triton_2019}. Both methods take the same model inputs: the time grid aligned with observation dates and volatility changes, the integrals of \(r(t)-q_i\) over each step, the local volatility functions and the discounted coupons. The kernel evaluates local volatility by linear interpolation in a table of \(2^{17}\) equally spaced log prices on \([-2.5,2.5]\), which contains all volatility nodes, and Appendix~\ref{app:ref} bounds the resulting price error by the lookup allowance \(U_{\mathrm{tab}}\). In end-to-end tests that force redemption on a fixed observation date, both methods reproduce the discounted coupon to a relative accuracy of \(10^{-12}\). For the convergence comparison, we use the unextrapolated Euler estimator of \(P_m\), where \(m\) denotes the nominal number of time steps per month. For the following extrapolation comparisons and subsequent accuracy checks, we additionally use estimators based on paired level differences and Richardson extrapolation. Following the coupling strategy used in multilevel MC~\cite{giles_multilevel_2008}, fine and coarse paths are driven by the same underlying Brownian increments. This coupling reduces the variance of the estimated price difference between successive time grids. Appendix~\ref{app:mc} details the estimators.

We compare the methods by the runtime that each needs to reach a given relative error target. Both methods are scored under the same refinement screen. A configuration receives the worst error found over itself and every finer configuration tested in the same family, which is a set of configurations that share every discretisation choice except the parameters that control refinement. Thus, a coarse configuration that looks accurate only because its errors cancel cannot qualify, because a finer configuration in its family exposes the larger error. For FS-TT this error is the price discrepancy from the reference, and for GPU Euler it is the estimated time-discretisation bias. We call the result the screened error. 

A two-asset example shows how a coarse configuration can appear accurate. An unextrapolated FS-TT solve with \(k=1\), \(a=0.13\), four steps per month and rounding tolerance \(3\times10^{-5}\) prices within \(2.3\times10^{-5}\) of the reference price. Refining the time step alone changes its price by \(-8.9\times10^{-5}\) of the reference price, while refining the spatial grid alone changes it by \(+8.2\times10^{-5}\), so its accuracy rests on cancellation between the two errors. Without the refinement screen, this solve qualifies at \(10^{-4}\). Its median warm runtime is \(0.158\)~s, against \(19.25\)~s for the unscreened Euler estimator \(P_{128}\) timed alongside it, a runtime ratio of \(121.5\) that would enter a comparison without the screen. The screen raises the score of the solve to \(2.4\times10^{-4}\) and excludes it. For GPU Euler, the fastest level that qualifies without the screen also qualifies with it at every asset count.

For FS-TT, a refinement family is defined by a fixed spatial grid or grid pair, grid stretch, splitting ordering and extrapolation rule. Within each family, refinement consists of increasing the number of time steps, tightening the rounding tolerance, or both. Let \(\mathcal F(\kappa)\) denote the set comprising configuration \(\kappa\) and all its tested refinements within the same family.

To avoid underestimating the residual error within a family, we introduce a family floor \(F\), an empirical error floor based on three anchor solves. The finest anchor uses 64 time steps per month and a rounding tolerance of \(10^{-8}\). Its two neighbours either halve the number of time steps or relax the rounding tolerance to \(10^{-7}\), respectively. Denoting the corresponding prices by \(P_a\), \(P_t\) and \(P_\eta\), we define
\begin{equation}
F=|P_a-P_{\mathrm{ref}}|
  +|P_a-P_t|
  +|P_a-P_\eta|,
\end{equation}
where \(P_{\mathrm{ref}}\) is the independent reference price. The floor thus accounts for both the reference discrepancy at the finest anchor and its sensitivity to temporal and rounding refinement.

With \(P_{\mathrm{FS}}(\kappa')\) denoting the FS-TT price for configuration \(\kappa'\), the screened error of FS-TT is defined as
\begin{equation}
E_{\mathrm{FS}}(\kappa)=\frac{U+\max\left\{F,\ \max_{\kappa'\in\mathcal F(\kappa)}
          |P_{\mathrm{FS}}(\kappa')-P_{\mathrm{ref}}|\right\}}{P_{\mathrm{ref}}},
\end{equation}
where \(U\) is the uncertainty allowance associated with the reference price (Appendix~\ref{app:ref}).

For GPU Euler MC, temporal refinement controls the discretisation bias, while increasing the number of paths reduces the variance of the estimator. At each time level \(m\), we construct a conservative bias score by adding to the estimated absolute bias a margin of a fixed number of standard errors of the bias estimate and the non-sampling reference allowances. As in the FS-TT refinement screen, the screened bias \(e_m\) is defined as the maximum of these scores over level \(m\) and all finer tested levels. With one-path variance \(v_m\) and \(M\) independent paths, the screened error of MC is the relative root mean square error (RMSE)
\begin{equation}
E_{\mathrm{MC}}(m,M)
=\frac{\sqrt{e_m^2+v_m/M}}{P_{\mathrm{ref}}}.
\end{equation}
The screened bias sets an error floor for each time grid: a relative error target at or below \(e_m/P_{\mathrm{ref}}\) cannot be met by increasing the number of paths alone.

For each method, the time--accuracy curve reports the shortest runtime among all tested configurations whose screened error meets the prescribed relative error target. We characterise empirical convergence by fitting \(E(t_{\mathrm{run}})\propto t_{\mathrm{run}}^{-\alpha}\), where \(E(t_{\mathrm{run}})\) denotes the screened error at runtime \(t_{\mathrm{run}}\), and call \(\alpha\) the convergence rate. A larger \(\alpha\) indicates a faster reduction in error with increasing computational time.

While the convergence rate characterises how fast the error decreases, the crossover identifies where the relative computational advantage changes. To locate a crossover, we compare runtimes at fixed relative error targets. Two adjacent tested targets at which the faster method changes define a crossover bracket. The crossover brackets reported below are model-based, comparing measured FS-TT runtimes with modelled GPU runtimes that include data setup.

Configuration search uses a separate development reference price (Appendix~\ref{app:ref}). All price accuracy scores reported below, including those that define the time--accuracy curves and the fitted exponents, are evaluated against the independent reference.

\subsection{Independent confirmation and timing}

The independent confirmation tests configurations that were selected on development data and fixed before the independent reference was generated, so the reference plays no part in their selection. We set a relative error target of \(10^{-4}\), which corresponds to the absolute tolerance \(\varepsilon_{\mathrm{abs}}=10^{-4}P_{\mathrm{ref}}\), where \(P_{\mathrm{ref}}\) is the independent reference price and \(U\) its absolute uncertainty allowance. An FS-TT price \(P_{\mathrm{FS}}\) passes if
\begin{equation}
|P_{\mathrm{FS}}-P_{\mathrm{ref}}|+U\le \varepsilon_{\mathrm{abs}}.
\label{eq:passfs}
\end{equation}
Because \(U\) bounds the error of \(P_{\mathrm{ref}}\) itself, a passing price lies within \(\varepsilon_{\mathrm{abs}}\) of the exact model price, under the assumptions and error probabilities stated below.

For MC, let \(e_U\) and \(v_U\) denote upper bounds on the absolute bias and the variance of the estimator, respectively. A configuration passes the confirmation test if the resulting RMSE bound satisfies
\begin{equation}
\sqrt{e_U^2+v_U}\leq\varepsilon_{\mathrm{abs}}.
\end{equation}
As a separate consistency check, we compare the empirical mean and variance obtained from 30 independent MC runs for each configuration with their predicted values. Appendix~\ref{app:ref} gives the construction of \(U\), \(e_U\) and \(v_U\), together with the assumptions on which they rely.

Each leg of the note defines a separate confirmation family with a family-wise error budget of 5\%. Using a Bonferroni allocation, we divide this budget equally among the four asset counts, assigning 1.25\% to each. Within each asset count, the budget is further allocated among the reference allowances, the MC bias and variance bounds, and the speed test, with 0.125\% assigned to the speed test.

The construction of the error bounds relies on three assumptions: (i) the residual time discretisation error of the reference decreases at least linearly with the time step on the finest temporal levels; (ii) the observed price change under refinement of the volatility lookup table bounds the remaining lookup error; and (iii) the sample means used to construct the statistical bounds are approximately normally distributed.

FS-TT runs on a single performance core of an Intel Core i7-13700K with one BLAS thread, whereas MC uses a full NVIDIA GeForce RTX 3090 Ti. Warm timings measure a complete pricing call after warm-up, including grid and propagator construction for FS-TT, and data setup, simulation and reductions for MC\@. Configuration search and reference generation are treated as one-off costs and excluded from the timed call. Cold timings additionally include process start-up.

In the independent confirmation, we define the warm speedup as the ratio of the geometric mean MC runtime to the geometric mean FS-TT runtime,
\begin{equation}
\mathcal R=\exp\left(\overline{\log t_{\mathrm{MC}}}-\overline{\log t_{\mathrm{FS}}}\right),
\end{equation}
where the bars denote sample means over the \(K_{\mathrm{MC}}=30\) MC and \(K_{\mathrm{FS}}=10\) FS-TT warm calls. Treating the log runtimes of separate calls as independent and approximately normally distributed, we apply Welch's \(t\) statistic and obtain the one-sided lower confidence bound \(\mathcal R\exp(-t_{\nu_{\mathrm W},1-p_{\mathrm e}}S)\), where \(S^2=s_{\mathrm{MC}}^2/K_{\mathrm{MC}}+s_{\mathrm{FS}}^2/K_{\mathrm{FS}}\), \(s^2\) denotes the sample variance of the log runtimes, \(\nu_{\mathrm W}\) is the Welch--Satterthwaite number of degrees of freedom and \(p_{\mathrm e}=0.00125\) is the error probability. When the direction of the speed comparison is not specified in advance, as for the put leg in Appendix~\ref{app:ki}, we split this error probability equally between the two directions.

\section{Results}
\label{sec:results}

\subsection{Convergence and crossover}

Without extrapolation, FS-TT exhibits a larger fitted convergence rate than GPU Euler MC across all tested asset counts (Table~\ref{tab:rates}). The FS-TT rate ranges from \(1.07\) to \(1.52\), corresponding to \(3.0\) to \(4.9\) times the MC rate at the same asset count.

\begin{figure}[t]
\centering
\includegraphics[width=0.9\linewidth]{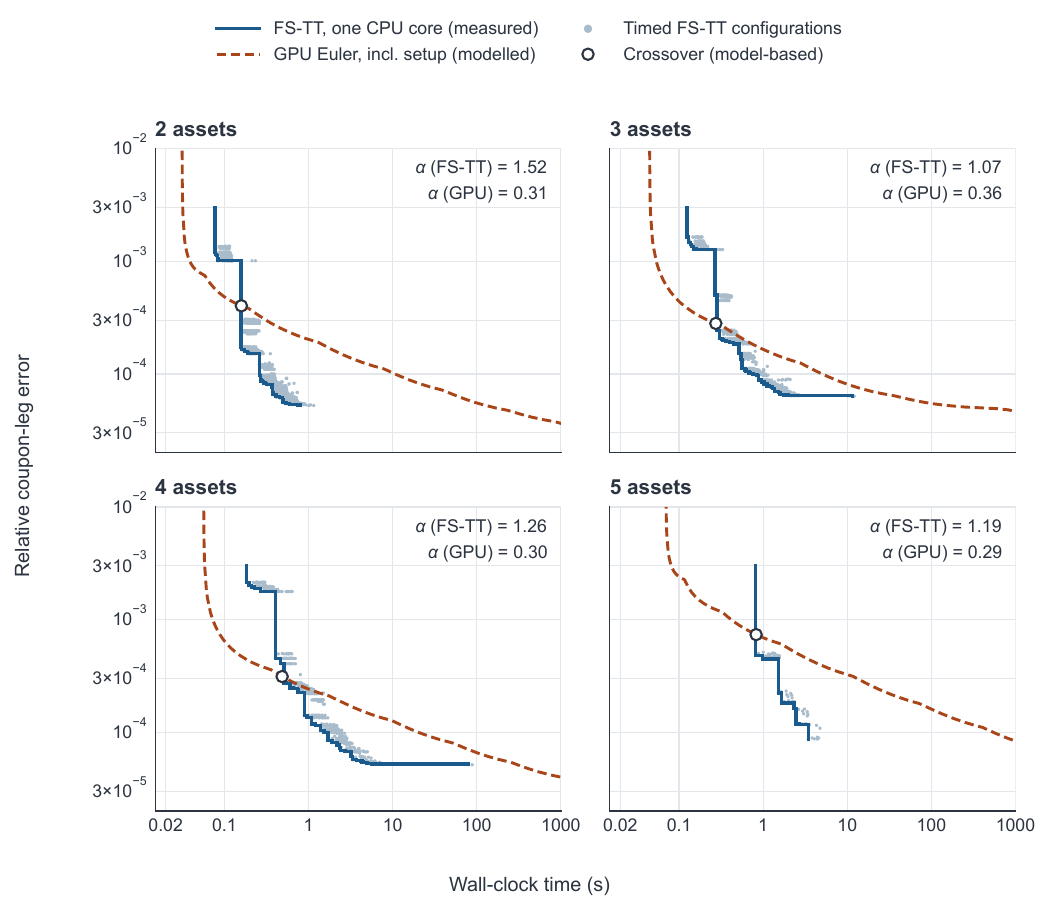}
\caption{Time to reach a screened coupon-leg error without extrapolation. At a given error (vertical axis), the curve farther to the left gives the shorter runtime. Blue steps show the fastest median warm FS-TT time on one CPU core, and grey points show all timed FS-TT configurations. Orange curves show modelled GPU Euler runtimes including data setup. The convergence rates \(\alpha\) are fitted over the common window of Table~\ref{tab:rates}, and the open circles mark its model-based crossovers.}
\label{fig:convergence}
\end{figure}

Figure~\ref{fig:convergence} compares the time--accuracy curves of the two methods. The blue step curves show the shortest measured FS-TT runtime at each relative error target under the refinement screen (Appendix~\ref{app:config}), while the orange curves show GPU runtimes modelled from measured batch costs, including data setup. The fitted convergence rates, crossover brackets and speedups reported in Table~\ref{tab:rates} are all derived from the same runtime data.

\begin{table}[t]
\centering
\caption{Convergence without extrapolation. Both convergence rates are fitted over the common window \([1.09\times10^{-4},3\times10^{-4}]\). The model-based crossover column brackets the relative error at which the faster method changes, using the GPU cost model including setup. The last two columns give modelled GPU Euler runtime divided by measured FS-TT runtime at the indicated relative error targets.}
\label{tab:rates}
\begin{tabular}{rccccc}
\toprule
 & \multicolumn{2}{c}{Convergence rate \(\alpha\)} & Crossover bracket & \multicolumn{2}{c}{Speedup at target} \\
\(n\) & FS-TT & GPU Euler & (units of \(10^{-4}\)) & \(2\times10^{-4}\) & \(10^{-4}\) \\
\midrule
2 & 1.52 & 0.31 & 3.9--4.1 & 6.7 & 40 \\
3 & 1.07 & 0.36 & 2.7--2.9 & 1.8 & 6.6 \\
4 & 1.26 & 0.30 & 3.0--3.2 & 2.3 & 13 \\
5 & 1.19 & 0.29 & 7.2--7.5 & 27 & 157 \\
\bottomrule
\end{tabular}
\end{table}

We fit the convergence rates of both methods over a common range of relative error targets, \([1.09\times10^{-4},3\times10^{-4}]\), across all tested asset counts (Appendix~\ref{app:config}). The window lies above the error floors of both methods. For FS-TT, the screened error includes the reference uncertainty allowance \(U\) and therefore cannot fall below \(U/P_{\mathrm{ref}}\), which ranges from \(3.1\times10^{-5}\) to \(4.6\times10^{-5}\) for two to five assets (Appendix~\ref{app:ref}). The family floor \(F\) imposes a further lower bound of \((U+F)/P_{\mathrm{ref}}\) within each refinement family.

The fitted FS-TT convergence rates exceed the propagation-model prediction of unity in Eq.~\eqref{eq:cost}. These finite-window estimates reflect end-to-end pricing costs and screened errors rather than the asymptotic propagation model alone. 

The relative convergence advantage of FS-TT is robust to the choice of fitting window and timing repeat. Across the sensitivity tests, the FS-TT convergence rate remains at least \(2.8\) times that of GPU Euler MC. These tests include using asset-specific fitting windows, varying the upper endpoint of the common window to \(2\times10^{-4}\) or \(4\times10^{-4}\), and using the fastest or slowest timing repeat.

The runtime ordering reverses as the relative error target tightens (Table~\ref{tab:rates}). Below the lower endpoint of each crossover bracket, FS-TT is faster at every tested target. Halving the relative error target from \(2\times10^{-4}\) to \(10^{-4}\) increases the model-based speedup of FS-TT across all asset counts, from \(6.7\) to \(40\) for two assets and from \(27\) to \(157\) for five. At a relative error target of \(10^{-4}\), the measured FS-TT runtimes for two to five assets are \(0.26\), \(0.76\), \(1.53\) and \(3.43\)~s, respectively, compared with modelled GPU Euler runtimes of \(10.6\), \(5.0\), \(20.1\) and \(541\)~s.

As the relative error target \(\varepsilon\) approaches the Euler bias floor, a progressively smaller fraction of the error budget remains available for sampling error, so the required number of paths grows faster than \(\varepsilon^{-2}\), which helps explain why the fitted GPU Euler convergence rates fall below \(1/2\).

\subsection{Richardson extrapolation}

FS-TT retains its convergence advantage when both methods can use Richardson extrapolation. For FS-TT, RS and RST (Section~\ref{sec:method}) use either grid pair \(k=(0,1)\) or \(k=(1,4)\). The refinement screen and family floor of Section~\ref{sec:benchmark} apply to the extrapolated prices in the same way as to the unextrapolated prices.

For each relative error target, the GPU curve reports the shortest modelled runtime among configurations that satisfy the error criterion, considering direct Euler sampling, paired multilevel Euler and two multilevel Richardson estimators (Appendix~\ref{app:mc}). The two Richardson estimators assume leading temporal bias orders of \(p=1\) and \(p=2\), respectively. We apply the refinement screen separately to each estimator. For multilevel estimators, paths are allocated across levels to minimise computational cost for a prescribed sampling variance~\cite{giles_multilevel_2008}.

\begin{figure}[t]
\centering
\includegraphics[width=0.9\linewidth]{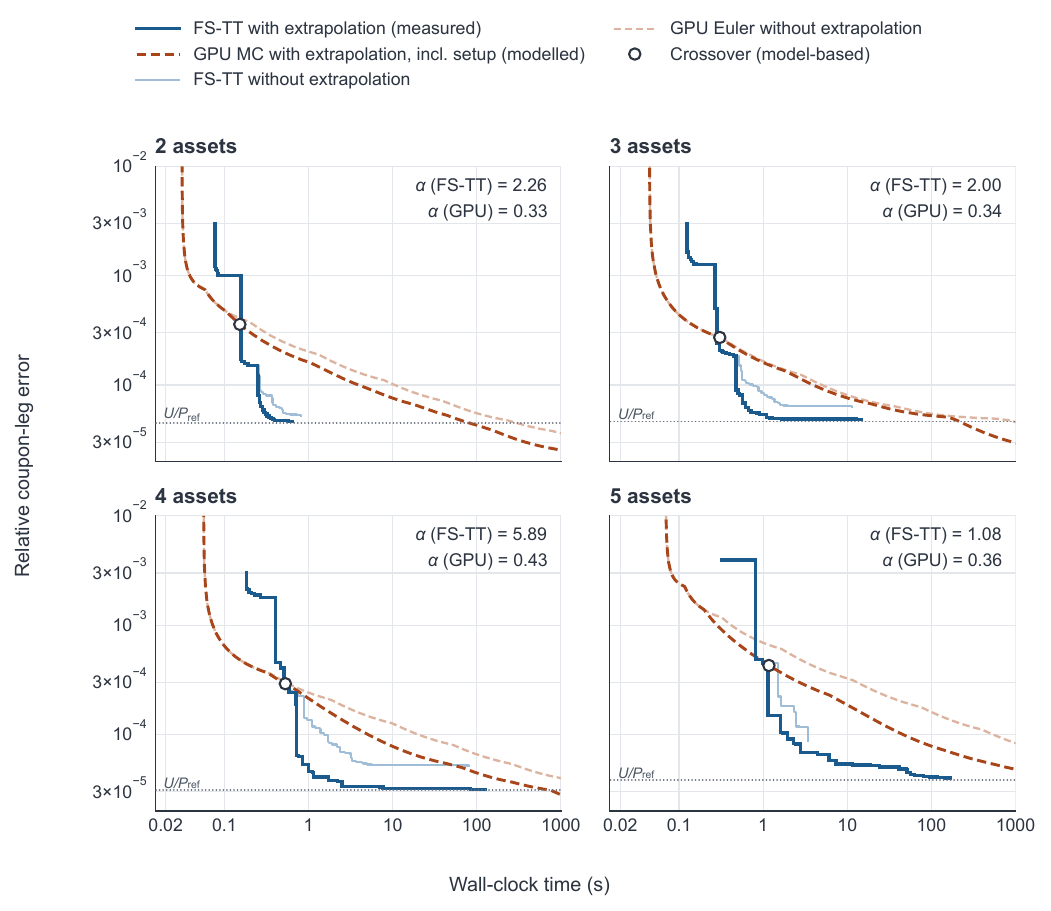}
\caption{Runtime required for the screened coupon-leg error to meet a relative error target, with and without extrapolation.
Dark blue steps show the shortest eligible FS-TT runtime on one CPU core across single solves, RS and RST\@.
Dark dashed curves show the shortest modelled GPU runtime, including data setup, across the four eligible estimator types.
Light curves show the corresponding comparisons without extrapolation.
Dotted grey lines mark the relative reference allowance \(U/P_{\mathrm{ref}}\), which imposes a lower bound on the FS-TT screened error.
Open circles indicate the model-based crossovers below which FS-TT is faster at every tested target.
For five assets, two additional crossings occur between \(4.4\times10^{-4}\) and \(5.1\times10^{-4}\).}
\label{fig:richardson}
\end{figure}

Figure~\ref{fig:richardson} shows the time--accuracy curves. Over the common fit window \([6.02\times10^{-5},3\times10^{-4}]\) (Appendix~\ref{app:config}), the fitted FS-TT convergence rates for two to five assets are \(2.26\), \(2.00\), \(5.89\) and \(1.08\), respectively, corresponding to \(3.0\) to \(13.7\) times the GPU MC rates of \(0.33\), \(0.34\), \(0.43\) and \(0.36\).

The relative convergence advantage of FS-TT persists across a range of sensitivity checks, with the ratio of the fitted convergence rates remaining at least \(1.6\). These checks include using asset-specific fit windows, varying the upper endpoint to \(2\times10^{-4}\) or \(4\times10^{-4}\), increasing the FS-TT margin factor of the lower window endpoint from \(1.25\) to \(1.5\) (Appendix~\ref{app:config}), using the pooled empirical time order \(p=1.8\), fitting only the vertices of the FS-TT curves, and using the fastest or slowest timing repeat.

Against this GPU baseline, the model-based crossover brackets are \(3.5\)--\(3.7\), \(2.7\)--\(2.8\) and \(2.8\)--\(3.0\) for two to four assets, respectively, in units of \(10^{-4}\) relative error. For five assets, FS-TT is faster at every tested target below the crossover bracket of \(4.2\)--\(4.4\). Between \(4.4\) and \(5.1\), the modelled curves cross twice more. However, the runtime differences in this range are only a few percent, comparable to the observed prediction deviations of the GPU cost model. The model therefore cannot reliably resolve the runtime ordering in this range.

The computational advantage of FS-TT also becomes more pronounced at tighter error targets. At a relative error target of \(10^{-4}\), the FS-TT runtimes for two to five assets are \(0.25\), \(0.47\), \(0.72\) and \(1.93\)~s, respectively, compared with modelled GPU runtimes of \(3.9\), \(3.9\), \(5.1\) and \(45.8\)~s. The corresponding model-based speedups of \(16\), \(8.3\), \(7.1\) and \(24\) increase to \(53\), \(27\), \(19\) and \(58\) at a tighter target of \(7\times10^{-5}\).

Richardson extrapolation reduces the FS-TT error floor to nearly the limit imposed by reference uncertainty (Fig.~\ref{fig:richardson}). Across the tested asset counts, the lowest screened errors decrease from \((5.1\text{--}8.7)\times10^{-5}\) to \((3.2\text{--}4.8)\times10^{-5}\). These errors are no more than \(5\%\) above the reference allowance \(U/P_{\mathrm{ref}}\), indicating that the lowest FS-TT screened errors are dominated by reference uncertainty rather than the remaining FS-TT discrepancies. For five assets, the lowest screened error more than halves, from \(8.7\times10^{-5}\) to \(4.0\times10^{-5}\), thereby reaching accuracy targets unattainable by any of the tested single-solve configurations. For GPU MC, by contrast, the bias estimate shares its level samples with the reference price, so its standard error already accounts for the reference sampling uncertainty (Appendix~\ref{app:ref}), and the screened error can fall below \(U/P_{\mathrm{ref}}\).

We estimate the cost of an extrapolated price by summing the median warm runtimes of its component solves. To assess the accuracy of this estimate, 18 extrapolated configurations were also timed as complete pricing calls under the original timing protocol. Their measured runtimes ranged from \(0.997\) to \(1.037\) times the corresponding sums. Six additional configurations timed subsequently as a diagnostic, including three four-asset RST configurations, yielded ratios between \(0.992\) and \(1.000\). These checks support the use of summed component runtimes as a proxy for the cost of an extrapolated pricing call.

The GPU cost model was fixed before the independent confirmation. Its predictions differ by at most \(4.2\%\) from the five measured median warm runtimes, comprising the four confirmation configurations in Table~\ref{tab:confirmed} and the unscreened estimator described in Section~\ref{sec:benchmark}. This agreement supports the use of the GPU cost model in constructing the time--accuracy curves.

\subsection{Independent high-accuracy confirmation}

The preceding time--accuracy curves select the fastest eligible configuration at each target and rely on modelled GPU runtimes. To independently confirm performance at a relative error target of \(10^{-4}\), we measure complete pricing calls on both devices for the configurations fixed under the protocol of Section~\ref{sec:benchmark}. All four FS-TT configurations use RS on the grid pair \(k=(0,1)\). The three-asset GPU configuration uses the paired multilevel Euler estimator \(P_{32}\), while the other three use multilevel Richardson estimators (Appendix~\ref{app:config}).

Both methods pass the independent accuracy test at every asset count (Table~\ref{tab:confirmed}), and all four MC configurations pass the mean and variance consistency checks. For two assets, for example, the median warm runtimes are \(0.252\)~s on one CPU core and \(4.512\)~s on the GPU\@. Across two to five assets, the warm speedups based on geometric mean runtimes are \(17.9\), \(10.4\), \(14.2\) and \(24.3\), respectively. For the coupon leg at the prescribed error target, the one-sided lower confidence bounds support a speedup of at least tenfold across all tested asset counts. When process start-up is included, the corresponding cold speedups are \(13.6\), \(8.9\), \(12.2\) and \(21.7\).

\begin{table}[t]
\centering
\caption{Independent confirmation at a relative error target of \(10^{-4}\).
Both error bounds are normalised by \(P_{\mathrm{ref}}\) and expressed in units of \(10^{-4}\).
The reported runtimes are warm medians.
Speedups are calculated from geometric mean runtimes, with one-sided lower confidence bounds obtained using the log-runtime analysis at an error probability of \(0.00125\).}
\label{tab:confirmed}
\begin{tabular}{ccccccc}
\toprule
\(n\) & FS-TT bound & MC RMSE bound & FS-TT (s) & MC (s) & Speedup & Lower bound \\
\midrule
2 & 0.753 & 0.956 & 0.252 & 4.512 & 17.9 & 17.73 \\
3 & 0.747 & 0.904 & 0.531 & 5.564 & 10.4 & 10.11 \\
4 & 0.495 & 0.721 & 0.892 & 12.721 & 14.2 & 14.00 \\
5 & 0.592 & 0.909 & 3.090 & 75.279 & 24.3 & 24.07 \\
\bottomrule
\end{tabular}
\end{table}

\subsection{Convergence of Greeks}
\label{sec:greeks}

The convergence advantage of FS-TT extends from pricing to the computation of Greeks. For benchmarking, we use a GPU MC estimator that also computes all Greeks from a single set of simulated paths. The estimator expresses each Greek as the expectation of the payoff multiplied by a stochastic weight constructed from the Gaussian increments over the first month~\cite{broadie_estimating_1996,fournie_applications_1999}. This approach avoids direct differentiation of the discontinuous payoff and requires no additional path simulations for individual Greeks. For each accuracy target, we select the fastest among the single-grid Euler, multilevel Euler, and multilevel Richardson estimators as the data point (Appendix~\ref{app:greeks}).

The Greeks are computed for the coupon leg on a smooth local volatility surface. Linear interpolation in \(u_i\) would introduce a discontinuity in the slope at the evaluation point \(u_i=1\), leading to a slow-decaying bias in the MC estimator, and invalidating its Richardson extrapolation. We therefore use a cubic spline through the same nodes and keep all other model inputs unchanged to build the smooth local volatility surface. For each class of cash Greeks, the relative error is defined as the largest absolute component error divided by the largest absolute reference component in that class. The reference Greeks are obtained from an extrapolated FS-TT solve, since an MC reference that is accurate enough for the tighter error targets would require \(1{,}500\) GPU hours or more. An independent MC estimate agrees with every reference component within \(2.4\) standard errors (Appendix~\ref{app:greeks}).

\begin{figure}[t]
\centering
\includegraphics[width=0.95\linewidth]{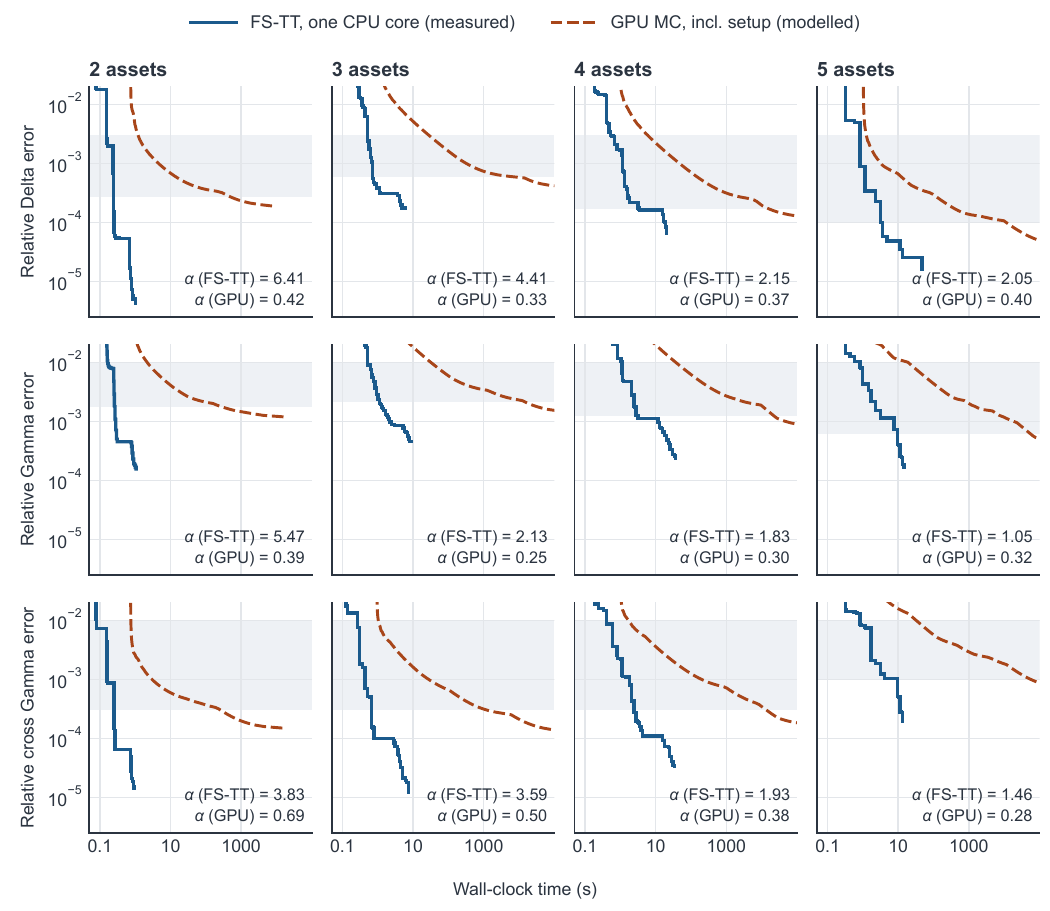}
\caption{Runtime required for the cash Greeks to meet a relative error target, for Delta (top), Gamma (middle) and cross Gamma (bottom). Blue steps show the shortest eligible FS-TT runtime on one CPU core across single solves and RS. Dashed curves show the shortest modelled GPU runtime, including setup, across the Euler, multilevel and Richardson variants of the MC estimator. Shading marks the window over which the convergence rates \(\alpha\) of each panel are fitted.}
\label{fig:greeks}
\end{figure}

FS-TT converges faster than GPU MC for every class of Greeks and every asset count tested, as shown in Table~\ref{tab:greeks} and Fig.~\ref{fig:greeks}. The fitted FS-TT convergence rates range from \(1.05\) to \(6.41\), which are \(3.2\) to \(15.1\) times the corresponding MC rates of \(0.25\) to \(0.69\). The lower MC rates can be explained by the structure of the estimator. For multilevel MC, the discontinuous payoff lowers the rate below the sampling limit of \(1/2\), because the variance of the level differences decreases only as \(\Delta t^{1/2}\), while the cost per path grows as \(\Delta t^{-1}\). Multilevel theory therefore predicts a convergence rate of \(2/5\) for a first-order bias and \(4/9\) after second-order extrapolation~\cite{giles_multilevel_2008}, compared with \(1/3\) for standard MC on a single time grid with first-order bias. The fixed setup time raises some of the fitted MC rates, to as much as \(0.69\). Once it is excluded, all twelve rates fall between \(0.25\) and \(0.40\), below the sampling limit (Appendix~\ref{app:greeks}). FS-TT is not subject to these sampling constraints, as its error only comes from discretisation and TT rounding.

\begin{table}[t]
\centering
\caption{Convergence rates of the cash Greeks for both methods. The rates \(\alpha\) are fitted over the shaded windows of Fig.~\ref{fig:greeks}. The ratio is the FS-TT rate divided by the MC rate, calculated before rounding.}
\label{tab:greeks}
\begin{tabular}{rccccccccc}
\toprule
 & \multicolumn{3}{c}{Delta} & \multicolumn{3}{c}{Gamma} & \multicolumn{3}{c}{Cross Gamma} \\
\(n\) & FS-TT & MC & Ratio & FS-TT & MC & Ratio & FS-TT & MC & Ratio \\
\midrule
2 & 6.41 & 0.42 & 15.1 & 5.47 & 0.39 & 14.2 & 3.83 & 0.69 & 5.6 \\
3 & 4.41 & 0.33 & 13.2 & 2.13 & 0.25 & 8.4 & 3.59 & 0.50 & 7.2 \\
4 & 2.15 & 0.37 & 5.8 & 1.83 & 0.30 & 6.0 & 1.93 & 0.38 & 5.1 \\
5 & 2.05 & 0.40 & 5.2 & 1.05 & 0.32 & 3.2 & 1.46 & 0.28 & 5.1 \\
\bottomrule
\end{tabular}
\end{table}

For the speed of computing Greeks, FS-TT is faster than MC across the entire tested accuracy range, starting from the loosest target of \(10^{-2}\), whereas for pricing the crossover occurs below \(10^{-3}\). For the complete set of Greeks, one configuration of each method must meet the target in all three classes simultaneously, and its runtime equals that of the slowest class in Table~\ref{tab:greekstimes}. The resulting speedup increases as the error target tightens, from \(13\)--\(61\) at \(10^{-2}\) to \(85\)--\(2{,}100\) at \(3\times10^{-3}\). At the tighter target, FS-TT runtimes remain between \(0.25\) and \(2.1\)~s, while GPU MC runtimes rise to between \(21\) and \(1{,}970\)~s. The MC runtime is determined by the most expensive class of Greeks to estimate: Gamma for two to four assets and cross Gamma for five assets. The reported runtimes include the setup time for both methods.

We confirm these gains with complete calls measured on both devices. For each class and asset count, one FS-TT and one MC configuration are fixed from the curves of Fig.~\ref{fig:greeks} at a single relative error target, namely \(3\times10^{-3}\) for Delta, \(7\times10^{-3}\) for Gamma and \(5\times10^{-3}\) for cross Gamma. The FS-TT results are then tested against a new reference, an extrapolated FS-TT solution with a different grid stretch and a finer time step, and MC runs on new random streams (Appendix~\ref{app:greeks}). All twelve FS-TT configurations meet their targets with the reference allowance included, and all twelve MC configurations pass the mean and variance consistency checks (Table~\ref{tab:greeksconfirmed}). FS-TT is faster in every case, with median warm runtimes of \(0.16\) to \(1.9\)~s on one CPU core compared with \(0.83\) to \(136\)~s on the full GPU\@. The warm speedups range from \(1.5\) to \(103\), and every lower confidence bound exceeds one. For Gamma, the speedups are \(14.8\), \(103\), \(69.4\) and \(38.2\) for two to five assets, and the lower confidence bounds support a speedup of at least \(14\) at every asset count.

\begin{table}[t]
\centering
\caption{Confirmation for the cash Greeks at one relative error target per class. The target and the FS-TT error, which includes the reference allowance, are normalised by the class maximum and expressed in units of \(10^{-3}\). The reported runtimes are medians of ten warm calls. Speedups are calculated from geometric mean runtimes. The last column gives the lower confidence bound on the speedup at an error probability of \(0.0025\), where a value above one confirms that FS-TT is faster.}
\label{tab:greeksconfirmed}
\setlength{\tabcolsep}{5pt}
\begin{tabular}{lccccccc}
\toprule
Class & Target & \(n\) & FS-TT error ($10^{-3}$) & FS-TT (s) & MC (s) & Speedup & Lower bound \\
\midrule
Delta & 3 & 2 & 2.54 & 0.158 & 1.17 & 7.46 & 7.33 \\
 &  & 3 & 2.37 & 0.525 & 27.5 & 52.4 & 52.2 \\
 &  & 4 & 2.96 & 0.523 & 5.92 & 11.3 & 11.2 \\
 &  & 5 & 0.633 & 0.818 & 1.23 & 1.51 & 1.50 \\
Gamma & 7 & 2 & 4.44 & 0.248 & 3.68 & 14.8 & 14.6 \\
 &  & 3 & 6.50 & 0.655 & 67.7 & 103 & 102 \\
 &  & 4 & 6.50 & 1.128 & 78.4 & 69.4 & 69.2 \\
 &  & 5 & 0.676 & 0.985 & 37.7 & 38.2 & 38.0 \\
Cross Gamma & 5 & 2 & 0.0151 & 0.158 & 0.834 & 5.27 & 5.18 \\
 &  & 3 & 1.49 & 0.301 & 1.70 & 5.66 & 5.61 \\
 &  & 4 & 3.62 & 0.603 & 5.65 & 9.34 & 9.30 \\
 &  & 5 & 1.90 & 1.855 & 136 & 73.4 & 72.9 \\
\bottomrule
\end{tabular}
\end{table}

\subsection{Rank and asset count}

The accuracy benchmarks cover two to five assets. To investigate the dimensional scalability of the TT representation beyond this range, we increase the asset count to 32 while fixing the nominal number of time steps per month at 16 and the rounding tolerance at \(10^{-5}\). The TT cores are ordered by the sign of the common-factor loading, with positively loaded assets first and negatively loaded assets last, so that assets responding in the same direction to the common factor are grouped together in the TT chain. The benchmarks with two to five assets follow the same ordering.

On both spatial grids, the maximum rounded TT rank increases from 31--32 at five assets to 79--83 at 16 assets, before levelling off between 78 and 83 up to 32 assets (Table~\ref{tab:ranks}). The maximum ranks are also similar across the two spatial resolutions. Over the range from 12 to 32 assets, the measured runtime of a single solve scales approximately as \(n^{2.1}\) on both grids. This observed polynomial runtime growth contrasts with the exponential growth in the number of unknowns, \(N^n\), required by a full-grid representation.

\begin{table}[t]
\centering
\caption{Maximum rounded TT ranks and median warm runtimes of a single solve as a function of the asset count \(n\), with 16 nominal time steps per month and rounding tolerance \(10^{-5}\).
The spatial grids correspond to \(k=0\) and \(k=1\) with stretch \(a=0.15\), where \(N\) denotes the number of nodes per axis.}
\label{tab:ranks}
\begin{tabular}{r rr rr}
\toprule
 & \multicolumn{2}{c}{Maximum rank} & \multicolumn{2}{c}{Runtime (s)} \\
\(n\) & \(N=43\) & \(N=127\) & \(N=43\) & \(N=127\) \\
\midrule
5 & 31 & 32 & 1.56 & 5.02 \\
8 & 46 & 48 & 7.02 & 25.1 \\
12 & 62 & 65 & 21.4 & 79.1 \\
16 & 79 & 83 & 63.1 & 236 \\
24 & 80 & 83 & 129 & 472 \\
32 & 78 & 80 & 185 & 671 \\
\bottomrule
\end{tabular}
\end{table}

\section{Discussion}
\label{sec:discussion}

In applications such as daily valuation and scenario analysis, the cost of configuration search can be amortised over repeated valuations within the same product family. A search costing \(C_{\mathrm{setup}}\) contributes an average cost of \(C_{\mathrm{setup}}/J\) per price over \(J\) valuations. When the model coefficients, spatial grid and time discretisation remain unchanged, the one-dimensional propagators can also be reused. In the three-asset test of Section~\ref{sec:method}, propagator construction accounted for 18\% to 38\% of the runtime of a single pricing call. Propagator reuse could therefore further reduce the marginal cost of repeated valuations.

Beyond pointwise pricing, a single FS-TT solve provides a compressed representation of the value function over the entire grid, from which the spot Greeks follow directly. The same solve can therefore serve both valuation and sensitivity analysis (Sections~\ref{sec:readout} and~\ref{sec:greeks}).

The backward propagation framework also accommodates other payoff structures. In particular, the knock-in put leg is priced using the corresponding terminal payoff, observation update and lower boundary condition described in Appendix~\ref{app:ki}.

The operator decomposition suggests a natural extension to models with multiple common factors, each contributing a squared operator that can be treated by a separable quadrature step. The resulting rank growth and computational cost remain to be investigated. A further implementation direction is to accelerate the application of the one-dimensional propagators and TT rounding on a GPU\@.

\section{Conclusion}
\label{sec:conclusion}

We have developed an FS-TT method for pricing multi-asset structured products under local volatility. Splitting the generator allows the coupon leg to be priced entirely in TT format without constructing the full multidimensional grid tensor. Between observation dates, the common-factor step is approximated by a weighted sum of three separable propagators, while at each observation date a rank-one mask selects the states that redeem. Weighted TT rounding controls the rank growth arising from propagation and observation updates.

Across two to five assets, FS-TT exhibits faster empirical error reduction with increasing computational time than GPU MC\@. Without extrapolation, the fitted FS-TT convergence rates range from 1.07 to 1.52 and are 3.0 to 4.9 times the corresponding GPU Euler MC rates. With extrapolation available to both methods, the fitted FS-TT rates range from 1.08 to 5.89 and are 3.0 to 13.7 times the corresponding GPU MC rates. Moreover, Richardson extrapolation reduces the lowest FS-TT screened errors to within \(5\%\) of the reference uncertainty allowance, making further accuracy assessment primarily limited by the precision of the independent reference.

The model-based crossover analysis shows that FS-TT gains a computational advantage as the relative error target tightens, even when both methods have access to extrapolation. At a relative error target of \(10^{-4}\), independent confirmation of the coupon leg against multilevel GPU MC gives warm speedups of \(10.4\) to \(24.3\) for single-core FS-TT with two to five assets. The corresponding lower confidence bounds support at least a tenfold speedup across all tested asset counts.

The same backward solve yields the price and all first- and second-order spot sensitivities, and the convergence advantage carries over to these Greeks. For Delta, Gamma and cross Gamma on a smooth local volatility surface, the fitted FS-TT rates are 3.2 to 15.1 times the corresponding GPU MC rates. With configurations fixed in advance, complete timed calls confirm that FS-TT is faster for every class and asset count, with speedups of \(14.8\) to \(103\) for Gamma at a relative error target of \(7\times10^{-3}\).

The dimensional scaling experiments further show that, under fixed discretisation and rounding parameters, the maximum TT rank remains between 78 and 83 from 16 to 32 assets, while the measured runtime scales approximately as \(n^{2.1}\) from 12 to 32 assets on both tested grids. Although fixed-accuracy scaling beyond five assets remains to be established, these results demonstrate the potential of exploiting operator separability and low-rank tensor structure for high-dimensional, high-accuracy derivative pricing.

\clearpage
\appendix
\makeatletter
\renewcommand{\@seccntformat}[1]{\ifnum\pdfstrcmp{#1}{section}=0 Appendix~\fi\csname the#1\endcsname\quad}
\makeatother
\numberwithin{equation}{section}

\section{Contract and model inputs}
\label{app:model}

The contract terms are given in Section~\ref{sec:model}. Observation \(j\) falls on day
\[
D_j=\left\lfloor\frac{365j}{12}+\frac{1}{2}\right\rfloor,
\qquad j=1,\ldots,12,
\]
after the valuation date.

All market inputs are synthetic and are generated using a single random seed. The generation rules and parameter ranges were fixed before any pricing run. For a benchmark with \(n\) assets, we use the first \(n\) assets of the same 32-asset pool listed in Table~\ref{tab:assets}.

Table~\ref{tab:yield} lists the zero rates at the curve nodes, generated from a Nelson--Siegel parametrisation. We interpolate these rates linearly in maturity and use constant extrapolation beyond the endpoints. Denoting the interpolated zero rate by \(z(t)\), we approximate the instantaneous forward rate in Eq.~\eqref{eq:sde} by
\begin{equation}
r(t)=\frac{(t+d)z(t+d)-t z(t)}{d},
\end{equation}
where \(d=10^{-4}/12\) years.

Table~\ref{tab:assets} lists the common-factor loading \(b_i\) and continuous dividend yield \(q_i\) of each asset. The loading magnitudes lie between 0.35 and 0.85, and both signs occur. For distinct assets, the pairwise correlations are given by \(b_ib_j\), ranging from \(-0.67\) to \(0.69\) over the full asset pool and from \(-0.40\) to \(0.41\) over the first five assets.

The local volatility surface of asset \(i\) is generated from the following parametrisation, with \(x=\log u\):
\begin{equation}
\sigma_i(t,u)=
\min\Bigl\{
\max\Bigl\{
\bar\sigma_i(t)
\bigl[1+\gamma_i(t)
\bigl(\phi_i x+\sqrt{x^2+\zeta^2}-\zeta\bigr)\bigr],
\,0.05
\Bigr\},
\,0.75
\Bigr\},
\label{eq:lvformula}
\end{equation}
where
\begin{equation}
\bar\sigma_i(t)=
\bar\sigma_i^{\infty}
+\bigl(\bar\sigma_i^{0}-\bar\sigma_i^{\infty}\bigr)e^{-t/\tau_i},
\qquad
\gamma_i(t)=
\gamma_i\sqrt{\frac{t_{\mathrm{ref}}}{t+t_{\mathrm{ref}}}},
\end{equation}
with \(t_{\mathrm{ref}}=0.25\) years and \(\zeta=0.1\).
Here \(\bar\sigma_i(t)\) is the at-the-money volatility and \(\gamma_i(t)\) controls the smile strength, which decays with maturity. The negative parameter \(\phi_i\) introduces a downward skew, producing higher volatility on the low-price wing than on the corresponding high-price wing before the bounds of 0.05 and 0.75 are applied. The asset-specific parameters are listed in Table~\ref{tab:assets}.

We evaluate Eq.~\eqref{eq:lvformula} at the 20 price-ratio nodes
\(u=0.30,\allowbreak 0.40,\allowbreak 0.50,\allowbreak
0.60,\allowbreak 0.70,\allowbreak 0.80,\allowbreak
0.85,\allowbreak 0.90,\allowbreak 0.95,\allowbreak
1.00,\allowbreak 1.05,\allowbreak 1.10,\allowbreak
1.20,\allowbreak 1.30,\allowbreak 1.50,\allowbreak
1.75,\allowbreak 2.00,\allowbreak 2.50,\allowbreak
3.00,\allowbreak 3.50\)
and at six maturity nodes,
\(T_1\), \(T_2\), \(T_3\), \(T_6\), \(T_9\) and \(T_{12}\).
All six maturity nodes coincide with contractual observation dates.
The resulting volatility values are rounded to four decimal places and constitute the discrete market inputs used by both pricing methods. Between nodes, local volatility is determined by the interpolation rule described in Section~\ref{sec:model}.

\begin{table}[htbp]
\centering
\caption{Synthetic zero-rate curve. Maturities are expressed in years and zero rates in percent.}
\label{tab:yield}
\begin{tabular}{rrrr}
\toprule
Maturity & Rate (\%) & Maturity & Rate (\%) \\
\midrule
\(1/12\) & 3.3126 & 1 & 3.4102 \\
\(2/12\) & 3.3256 & 2 & 3.4413 \\
\(3/12\) & 3.3376 & 3 & 3.4347 \\
\(6/12\) & 3.3684 & 5 & 3.3852 \\
\(9/12\) & 3.3922 & 7 & 3.3334 \\
 &  & 10 & 3.2766 \\
\bottomrule
\end{tabular}
\end{table}

\begin{table}[htbp]
\centering
\caption{Parameters of the 32-asset synthetic market pool, including the common-factor loading \(b_i\), continuous dividend yield \(q_i\) and local volatility parameters of Eq.~\eqref{eq:lvformula}. The relaxation time \(\tau_i\) is expressed in years. A benchmark with \(n\) assets uses the first \(n\) rows of the table.}
\label{tab:assets}
\begin{tabular}{rrrrrrrr}
\toprule
\(i\) & \(b_i\) & \(q_i\) (\%) & \(\bar\sigma_i^{\infty}\) & \(\bar\sigma_i^{0}\) & \(\tau_i\) & \(\gamma_i\) & \(\phi_i\) \\
\midrule
1 & \(0.5508\) & 1.20 & 0.2008 & 0.2292 & 0.3648 & 0.9805 & \(-0.6164\) \\
2 & \(0.5989\) & 3.72 & 0.1991 & 0.2489 & 0.3607 & 1.8098 & \(-0.8513\) \\
3 & \(0.6816\) & 1.81 & 0.2534 & 0.2574 & 0.1384 & 1.7589 & \(-0.6603\) \\
4 & \(0.5595\) & 1.71 & 0.2081 & 0.1811 & 0.1656 & 1.1967 & \(-0.5210\) \\
5 & \(-0.5890\) & 0.67 & 0.2456 & 0.2397 & 0.3236 & 1.6110 & \(-0.7688\) \\
6 & \(0.4588\) & 0.02 & 0.1891 & 0.1763 & 0.1015 & 1.5914 & \(-0.7598\) \\
7 & \(0.7715\) & 2.91 & 0.2222 & 0.2773 & 0.1937 & 1.8210 & \(-0.6993\) \\
8 & \(0.3647\) & 2.53 & 0.2335 & 0.2195 & 0.2390 & 0.8519 & \(-0.4841\) \\
9 & \(-0.3790\) & 1.21 & 0.2770 & 0.3169 & 0.4622 & 1.7221 & \(-0.7027\) \\
10 & \(-0.4308\) & 1.81 & 0.2808 & 0.2908 & 0.4567 & 1.8519 & \(-0.6185\) \\
11 & \(0.7243\) & 2.49 & 0.2473 & 0.2448 & 0.4308 & 1.4989 & \(-0.8190\) \\
12 & \(0.4598\) & 2.92 & 0.2436 & 0.2307 & 0.1277 & 0.9968 & \(-0.6815\) \\
13 & \(-0.7947\) & 2.51 & 0.2721 & 0.3322 & 0.4608 & 1.0842 & \(-0.5825\) \\
14 & \(0.7271\) & 3.14 & 0.3072 & 0.3075 & 0.1250 & 1.4948 & \(-0.6738\) \\
15 & \(0.8161\) & 2.56 & 0.2554 & 0.2236 & 0.3008 & 1.1141 & \(-0.6940\) \\
16 & \(0.5333\) & 1.69 & 0.2601 & 0.2235 & 0.2703 & 1.6749 & \(-0.6838\) \\
17 & \(0.4716\) & 1.94 & 0.2129 & 0.2622 & 0.2914 & 1.8127 & \(-0.7713\) \\
18 & \(0.4467\) & 1.93 & 0.1878 & 0.1623 & 0.1760 & 1.2810 & \(-0.7082\) \\
19 & \(0.7525\) & 3.40 & 0.2401 & 0.3040 & 0.2224 & 1.7937 & \(-0.4185\) \\
20 & \(0.6164\) & 2.72 & 0.1846 & 0.2221 & 0.3562 & 0.8736 & \(-0.7918\) \\
21 & \(-0.4781\) & 0.27 & 0.1956 & 0.1731 & 0.4371 & 1.0572 & \(-0.6561\) \\
22 & \(0.5884\) & 2.99 & 0.2495 & 0.2595 & 0.3030 & 1.6964 & \(-0.8497\) \\
23 & \(0.5180\) & 2.43 & 0.2238 & 0.2232 & 0.3675 & 1.9380 & \(-0.5142\) \\
24 & \(0.7614\) & 1.12 & 0.2668 & 0.2668 & 0.3526 & 1.3567 & \(-0.4636\) \\
25 & \(0.6912\) & 2.12 & 0.2445 & 0.2714 & 0.1259 & 1.1027 & \(-0.7718\) \\
26 & \(0.8425\) & 0.13 & 0.2025 & 0.2416 & 0.4237 & 0.8529 & \(-0.8866\) \\
27 & \(0.6883\) & 2.37 & 0.3101 & 0.3157 & 0.4364 & 1.4332 & \(-0.8915\) \\
28 & \(0.5525\) & 3.79 & 0.2792 & 0.2386 & 0.3185 & 1.6596 & \(-0.5117\) \\
29 & \(0.6207\) & 1.09 & 0.2615 & 0.3387 & 0.1492 & 1.9146 & \(-0.8953\) \\
30 & \(0.5564\) & 3.19 & 0.2123 & 0.2062 & 0.2036 & 1.2342 & \(-0.8201\) \\
31 & \(0.3933\) & 3.15 & 0.1976 & 0.1984 & 0.3763 & 1.2628 & \(-0.5887\) \\
32 & \(-0.5674\) & 3.44 & 0.2511 & 0.2293 & 0.3907 & 1.1903 & \(-0.6880\) \\
\bottomrule
\end{tabular}
\end{table}

\section{Independent reference and uncertainty budget}
\label{app:ref}

The independent reference is the multilevel estimate \(\widehat P^{(1)}_{512}\) of the first-order Richardson combination \(P^{(1)}_{512}\) defined in Appendix~\ref{app:mc}. The base Euler mean and successive paired level differences are estimated using independent path pools. Within each pair, the coarse Brownian increments are obtained by summing the corresponding fine increments. The development reference used for configuration search is computed in the same way, including its own uncertainty allowance, from path pools disjoint from those of the independent reference.

The reference uncertainty allowance comprises four components,
\begin{equation}
U=U_{\mathrm{samp}}+U_{\mathrm{fp}}
  +U_{\mathrm{time}}+U_{\mathrm{tab}}.
\end{equation}
All statistical bounds rely on a normal approximation for the sample means and a Bonferroni allocation of error probabilities within each confirmation family. For each asset count, the error budget of \(0.0125\) is allocated as follows: \(0.0025\) to the reference sampling allowance, \(0.0025\) to the time allowance, \(0.000625\) to each of the two floating-point terms in \(U_{\mathrm{fp}}\) and \(U_{\mathrm{time}}\), \(0.00125\) to the lookup allowance, \(0.0025\) to the MC bias bound, \(0.00125\) to the MC variance bound and \(0.00125\) to the speed test. A two-sided bound with error probability \(p_{\mathrm e}\) uses the critical value \(z_{p_{\mathrm e}/2}\), where \(z_p=\Phi^{-1}(1-p)\) and \(\Phi\) is the standard normal distribution function, whereas the one-sided variance bound uses \(z_{p_{\mathrm e}}\).

The sampling allowance is \(U_{\mathrm{samp}}=z_{0.00125}\,\mathrm{SE}(P_{\mathrm{ref}})\), with \(z_{0.00125}\approx3.0233\), where the standard error combines the independent level pools of the reference estimator. Each of the other three components adds a statistical margin to an estimated discrepancy,
\begin{align}
U_{\mathrm{fp}} &= |\bar d_{\mathrm{fp}}|+z_{0.0003125}\,\mathrm{SE}(\bar d_{\mathrm{fp}}),\\
U_{\mathrm{time}} &= |\widehat D_{\mathrm{time}}|+z_{0.00125}\,\mathrm{SE}(\widehat D_{\mathrm{time}})
 +|\bar d_{\mathrm{time}}|+z_{0.0003125}\,\mathrm{SE}(\bar d_{\mathrm{time}}),\\
U_{\mathrm{tab}} &= |\bar d_{\mathrm{tab}}|+z_{0.000625}\,\mathrm{SE}(\bar d_{\mathrm{tab}}),
\end{align}
with \(z_{0.0003125}\approx3.4205\) and \(z_{0.000625}\approx3.2272\). Here \(\bar d_{\mathrm{fp}}\) is the mean single- minus double-precision difference of \(2P_{1024}-P_{512}\) on \(2^{28}\) matched coupled paths at the finest level. Because the level differences telescope in either precision, this difference measures the precision error of \(P^{(1)}_{512}\). The time difference \(\widehat D_{\mathrm{time}}=\widehat P^{(1)}_{512}-\widehat P^{(1)}_{256}=2\widehat\Delta_{1024}-\widehat\Delta_{512}\) is estimated from the reference pools, and \(\bar d_{\mathrm{time}}\) is its mean single- minus double-precision difference, obtained from matched runs with \(2^{28}\) and \(2^{27}\) coupled paths at the two finest levels. Finally, \(\bar d_{\mathrm{tab}}\) is the mean price difference between volatility lookup tables with \(2^{17}\) and \(2^{18}\) points on \(2^{30}\) matched paths at 128 steps per month. Table~\ref{tab:ref} reports the resulting allowances for both legs, and Tables~\ref{tab:refstats} and~\ref{tab:refdiff} list the means and standard errors from which each allowance can be recomputed. Because the listed entries are rounded, recomputed allowances can differ from the tabulated values in the last digit.

The time allowance assumes that the residual time discretisation error \(\rho_m\) of \(P^{(1)}_m\) at least halves in magnitude from \(m=256\) to \(m=512\). Since \(\rho_{256}=\rho_{512}-(P^{(1)}_{512}-P^{(1)}_{256})\), the condition \(|\rho_{512}|\le|\rho_{256}|/2\) implies \(|\rho_{512}|\le|P^{(1)}_{512}-P^{(1)}_{256}|\). The first two terms of \(U_{\mathrm{time}}\) bound this difference for the single-precision reference samples, and the last two terms account for their floating-point error. For both legs and all asset counts, the two finest differences \(P^{(1)}_{256}-P^{(1)}_{128}\) and \(P^{(1)}_{512}-P^{(1)}_{256}\) lie within \(2.0\) standard errors of zero (Table~\ref{tab:refstats}). The residual time error therefore lies below the statistical resolution of the reference samples, and the margin \(z_{0.00125}\,\mathrm{SE}(\widehat D_{\mathrm{time}})\) exceeds \(|\widehat D_{\mathrm{time}}|\) in every case. The lookup allowance assumes that the price change from \(2^{17}\) to \(2^{18}\) table points bounds the remaining lookup error. This allowance is below \(1.8\%\) of \(U\) on both legs, and increasing it tenfold leaves every confirmation decision in Tables~\ref{tab:confirmed} and~\ref{tab:put} unchanged.

To bound the MC bias, we write each estimator \(X\) of Appendix~\ref{app:mc} as \(\sum_{\ell=0}^{7}a^X_\ell Q_\ell\), where \(m_\ell=8\cdot2^\ell\), \(Q_0=P_8\) is the base level and \(Q_\ell=\Delta_{m_\ell}\) for \(\ell\ge1\) are the level differences. With \(a^{\mathrm{ref}}_\ell\) denoting the coefficients of \(P^{(1)}_{512}\), we apply the coefficient differences to the reference level pools,
\begin{equation}
\hat b=\sum_{\ell=0}^{7}\bigl(a^X_\ell-a^{\mathrm{ref}}_\ell\bigr)\widehat Q_\ell,
\qquad
\mathrm{SE}(\hat b)^2=\sum_{\ell=0}^{7}\bigl(a^X_\ell-a^{\mathrm{ref}}_\ell\bigr)^2\frac{\hat\varsigma_\ell^2}{K_\ell},
\end{equation}
where \(\widehat Q_\ell\), \(\hat\varsigma_\ell^2\) and \(K_\ell\) are the sample mean, sample variance and number of reference samples of level \(\ell\). Because the candidate and reference expectations are evaluated on the same samples, \(\mathrm{SE}(\hat b)\) accounts for their covariance, and reference sampling uncertainty enters through \(\mathrm{SE}(\hat b)\) rather than through a separate addition of \(U_{\mathrm{samp}}\). The bias bound adds the non-sampling allowances,
\begin{equation}
e_U=|\hat b|+z_{0.00125}\,\mathrm{SE}(\hat b)+U_{\mathrm{fp}}+U_{\mathrm{time}}+U_{\mathrm{tab}}.
\end{equation}
A confirmation run of estimator \(X\) uses \(M_\ell\) samples at level \(\ell\) with coefficient \(a_\ell=a^X_\ell\), so its variance is \(\sum_\ell a_\ell^2\varsigma_\ell^2/M_\ell\) (Appendix~\ref{app:mc}), where \(\varsigma_\ell^2\) is the one-sample variance of level \(\ell\). We bound this variance by
\begin{equation}
v_U=\sum_\ell\frac{a_\ell^2\hat\varsigma_\ell^2}{M_\ell}
+z_{0.00125}\left[\sum_\ell\frac{a_\ell^4\bigl(\hat\mu_{4,\ell}-\hat\varsigma_\ell^4\bigr)}{K_\ell M_\ell^2}\right]^{1/2},
\end{equation}
where \(\hat\mu_{4,\ell}\) is the sample fourth central moment of the \(K_\ell\) reference samples of level \(\ell\), and the second term applies a normal approximation to the sampling error of \(\hat\varsigma_\ell^2\). For the put leg with five assets, where two selection rules share the variance budget, \(v_U\) uses \(z_{0.000625}\) instead (Appendix~\ref{app:ki}). Table~\ref{tab:mcbounds} lists the components of the RMSE bound for every confirmation configuration, where \(\hat v=\sum_\ell a_\ell^2\hat\varsigma_\ell^2/M_\ell\) denotes the estimated variance. Independent confirmation paths are used only for the separate consistency checks on the mean and variance of each candidate estimator.

\begin{table}[htbp]
\centering
\caption{Independent reference prices and their uncertainty allowances for both legs.
All prices and absolute allowances are expressed in USD for the stated notional.
The total allowance \(U\) is calculated from unrounded components.
Dividing \(U\) by \(P_{\mathrm{ref}}\) gives the relative reference uncertainty, which sets a lower bound on the FS-TT screened error.}
\label{tab:ref}
\begin{tabular}{rrrrrrr}
\toprule
\(n\) & \(P_{\mathrm{ref}}\) & \(U_{\mathrm{samp}}\) & \(U_{\mathrm{fp}}\) & \(U_{\mathrm{time}}\) & \(U_{\mathrm{tab}}\) & \(U\) \\
\midrule
\multicolumn{7}{l}{Coupon leg}\\
2 & 5833.52 & 0.1313 & 0.0069 & 0.1214 & 0.0011 & 0.2607 \\
3 & 5377.86 & 0.1233 & 0.0098 & 0.1129 & 0.0014 & 0.2473 \\
4 & 4771.93 & 0.0710 & 0.0092 & 0.0666 & 0.0012 & 0.1480 \\
5 & 2262.65 & 0.0431 & 0.0062 & 0.0358 & 0.0013 & 0.0864 \\
\midrule
\multicolumn{7}{l}{Put leg}\\
2 & 40365.96 & 0.8028 & 0.0979 & 0.5659 & 0.0261 & 1.4927 \\
3 & 69122.26 & 1.3592 & 0.1098 & 0.9331 & 0.0371 & 2.4392 \\
4 & 82204.69 & 1.0503 & 0.1357 & 0.8987 & 0.0376 & 2.1222 \\
5 & 124936.70 & 2.1362 & 0.1195 & 1.4330 & 0.0510 & 3.7396 \\
\bottomrule
\end{tabular}
\end{table}

\begin{table}[htbp]
\centering
\caption{Standard errors of the independent reference prices and the two finest time differences, in USD. Here \(\widehat D_{256}=\widehat P^{(1)}_{256}-\widehat P^{(1)}_{128}\) and \(\widehat D_{\mathrm{time}}=\widehat P^{(1)}_{512}-\widehat P^{(1)}_{256}\), each given as mean \(\pm\) standard error.}
\label{tab:refstats}
\begin{tabular}{rrrr}
\toprule
\(n\) & \(\mathrm{SE}(P_{\mathrm{ref}})\) & \(\widehat D_{256}\) & \(\widehat D_{\mathrm{time}}\) \\
\midrule
\multicolumn{4}{l}{Coupon leg}\\
2 & 0.04344 & \(+0.01445\pm0.03082\) & \(+0.03766\pm0.02436\) \\
3 & 0.04079 & \(-0.01254\pm0.02940\) & \(-0.03090\pm0.02322\) \\
4 & 0.02347 & \(+0.01080\pm0.01674\) & \(-0.01382\pm0.01323\) \\
5 & 0.01425 & \(+0.01508\pm0.01029\) & \(+0.00292\pm0.00815\) \\
\midrule
\multicolumn{4}{l}{Put leg}\\
2 & 0.2655 & \(+0.1080\pm0.1772\) & \(-0.0209\pm0.1396\) \\
3 & 0.4496 & \(+0.2250\pm0.2965\) & \(+0.0757\pm0.2333\) \\
4 & 0.3474 & \(+0.4534\pm0.2316\) & \(-0.1842\pm0.1827\) \\
5 & 0.7066 & \(-0.0184\pm0.4720\) & \(+0.0647\pm0.3728\) \\
\bottomrule
\end{tabular}
\end{table}

\begin{table}[htbp]
\centering
\caption{Floating-point and lookup differences entering the reference allowances, in USD, given as mean \(\pm\) standard error.}
\label{tab:refdiff}
\begin{tabular}{rrrr}
\toprule
\(n\) & \(\bar d_{\mathrm{fp}}\) & \(\bar d_{\mathrm{time}}\) & \(\bar d_{\mathrm{tab}}\) \\
\midrule
\multicolumn{4}{l}{Coupon leg}\\
2 & \(-0.001121\pm0.001689\) & \(+0.001727\pm0.002458\) & \(-0.000178\pm0.000274\) \\
3 & \(+0.002405\pm0.002152\) & \(+0.002061\pm0.002830\) & \(-0.000531\pm0.000267\) \\
4 & \(-0.002883\pm0.001855\) & \(-0.003617\pm0.002685\) & \(+0.000380\pm0.000263\) \\
5 & \(-0.000270\pm0.001730\) & \(-0.000333\pm0.002327\) & \(+0.000471\pm0.000262\) \\
\midrule
\multicolumn{4}{l}{Put leg}\\
2 & \(+0.02040\pm0.02265\) & \(-0.01106\pm0.03270\) & \(+0.01661\pm0.00293\) \\
3 & \(+0.02314\pm0.02534\) & \(+0.02914\pm0.03594\) & \(+0.02618\pm0.00338\) \\
4 & \(+0.03495\pm0.02944\) & \(+0.02642\pm0.03967\) & \(+0.02648\pm0.00345\) \\
5 & \(-0.00068\pm0.03474\) & \(-0.07379\pm0.04891\) & \(+0.03709\pm0.00429\) \\
\bottomrule
\end{tabular}
\end{table}

\begin{table}[htbp]
\centering
\caption{Components of the MC RMSE bounds in the independent confirmation, in USD (variances in USD\(^2\)). For the put leg, the rule column gives the configuration selection rule defined in Appendix~\ref{app:ki}, and \(\varepsilon_{\mathrm{abs}}=10^{-4}P_{\mathrm{ref}}\).}
\label{tab:mcbounds}
\small
\setlength{\tabcolsep}{4pt}
\begin{tabular}{llllrrrrrr}
\toprule
Leg & \(n\) & Rule & Estimator & \(\hat b\pm\mathrm{SE}(\hat b)\) & \(e_U\) & \(\hat v\) & \(v_U\) & \(\sqrt{e_U^2+v_U}\) & \(\varepsilon_{\mathrm{abs}}\) \\
\midrule
Coupon & 2 & -- & \(P^{(2)}_{8}\) & \(-0.1277\pm0.0406\) & 0.3799 & 0.1665 & 0.1665 & 0.5576 & 0.5834 \\
Coupon & 3 & -- & \(P_{32}\) & \(+0.0776\pm0.0333\) & 0.3022 & 0.1449 & 0.1449 & 0.4860 & 0.5378 \\
Coupon & 4 & -- & \(P^{(1)}_{8}\) & \(-0.0750\pm0.0210\) & 0.2155 & 0.0720 & 0.0720 & 0.3442 & 0.4772 \\
Coupon & 5 & -- & \(P^{(1)}_{32}\) & \(+0.0252\pm0.0117\) & 0.1038 & 0.0316 & 0.0316 & 0.2058 & 0.2263 \\
Put & 2 & Both & \(P^{(1)}_{16}\) & \(-0.513\pm0.214\) & 1.850 & 9.445 & 9.446 & 3.587 & 4.037 \\
Put & 3 & Both & \(P^{(1)}_{16}\) & \(-1.455\pm0.358\) & 3.618 & 21.676 & 21.679 & 5.896 & 6.912 \\
Put & 4 & Both & \(P^{(1)}_{8}\) & \(-1.761\pm0.291\) & 3.714 & 45.887 & 45.890 & 7.726 & 8.220 \\
Put & 5 & Robust & \(P^{(1)}_{8}\) & \(-0.302\pm0.595\) & 3.704 & 120.323 & 120.333 & 11.578 & 12.494 \\
Put & 5 & Oracle & \(P^{(1)}_{8}\) & \(-0.302\pm0.595\) & 3.704 & 127.843 & 127.855 & 11.899 & 12.494 \\
\bottomrule
\end{tabular}
\end{table}

\section{Monte Carlo estimator family}
\label{app:mc}

Let \(P_m\) denote the Euler price expectation at \(m\) nominal time steps per month, and let \(\widehat\Delta_m\) estimate the level difference \(\Delta_m=P_m-P_{m/2}\) using coupled fine and coarse paths. Starting from a base level \(m_0\), the multilevel Euler estimator is
\begin{equation}
\widehat P_m^{\mathrm{ML}}
=\widehat P_{m_0}
+\sum_{\ell=1}^{L}\widehat\Delta_{2^\ell m_0},
\qquad m=2^L m_0,
\end{equation}
where the base sample mean and the successive level differences are estimated using independent path pools. By telescoping, this estimator preserves the Euler expectation \(P_m\). In the text and tables, we label each multilevel estimator by the expectation it targets: \(P_{32}\) denotes the multilevel Euler estimator of \(P_{32}\), and \(P^{(1)}_m\) and \(P^{(2)}_m\) denote the multilevel estimators of the combinations below. A hat marks a sample estimate.

We consider two mean combinations for multilevel Richardson--Romberg extrapolation~\cite{lemaire_pages_2017}:
\begin{align}
P^{(1)}_m &= 2P_{2m}-P_m,\\
P^{(2)}_m &= \tfrac13(8P_{4m}-6P_{2m}+P_m).
\end{align}
When the weak error admits an expansion in powers of the time step~\cite{talay_tubaro_1990}, the first combination cancels the linear error term, while the second cancels both the linear and quadratic terms.

Equivalently, these combinations can be expressed in terms of level differences as
\begin{align}
P^{(1)}_m &= P_m+2\Delta_{2m},\\
P^{(2)}_m &= P_m+\tfrac13(2\Delta_{2m}+8\Delta_{4m}).
\end{align}
A multilevel estimator thus combines independent levels \(\ell\), the base sample mean and the coupled level differences, with coefficients \(a_\ell\) read from these expressions. For example, \(P^{(2)}_8\) with base level \(m_0=8\) uses the coefficients \(1\), \(2/3\) and \(8/3\) for \(P_8\), \(\Delta_{16}\) and \(\Delta_{32}\). With one-sample variance \(\varsigma_\ell^2\), cost per sample \(\mathcal C_\ell\) and \(M_\ell\) samples, the estimator variance is \(\sum_\ell a_\ell^2\varsigma_\ell^2/M_\ell\). Minimising the total cost \(\sum_\ell\mathcal C_\ell M_\ell\) subject to a variance budget \(v_\star\) gives~\cite{giles_multilevel_2008}
\begin{equation}
M_\ell=\frac{|a_\ell|\varsigma_\ell}{v_\star\sqrt{\mathcal C_\ell}}\sum_{\ell'}|a_{\ell'}|\varsigma_{\ell'}\sqrt{\mathcal C_{\ell'}}.
\end{equation}
We evaluate this allocation with measured estimates of \(\varsigma_\ell^2\), taken from development data for the independent confirmation, and with \(\mathcal C_\ell\) taken from the measured batch costs, using batches of coupled fine--coarse path pairs for the level differences, and round each \(M_\ell\) up as described in Appendix~\ref{app:config}.

\section{Benchmark configurations and timing}
\label{app:config}

For the convergence comparison in Fig.~\ref{fig:convergence}, we use the same set of time-step counts and rounding tolerances across all FS-TT refinement families. For each asset count, two splitting orderings, five grid indices \(k\in\{0,\ldots,4\}\) and three stretch parameters \(a\in\{0.13,0.15,0.18\}\) define 30 families. Each family contains 17 time-step counts ranging from 4 to 64 per month, combined with five rounding tolerances ranging from \(10^{-4}\) to \(10^{-6}\), together with three anchor configurations used to determine the family floor. This gives 88 configurations per family and \(10{,}560\) configurations across the four asset counts.

A preliminary scan provides a price and runtime for each configuration. Using the development reference price and its uncertainty allowance (Appendix~\ref{app:ref}), we construct a preliminary time--accuracy curve from the shortest eligible scan runtimes. We then formally time all eligible configurations whose preliminary runtime is within a factor of 1.5 of the corresponding minimum, together with a supplementary set of configurations near each crossover. In total, \(1{,}194\), \(651\), \(506\) and \(70\) configurations are formally timed for two to five assets, respectively. Each plotted FS-TT runtime is the median of three complete warm pricing calls, and the plotted curves score these formally timed configurations against the independent reference.

The GPU Euler cost model covers time levels \(m=8\cdot2^\ell\) steps per month for \(\ell=0,\ldots,7\). Path counts are rounded up to multiples of \(16{,}384\), and full batches of \(16{,}777{,}216\) paths are assigned their measured runtimes. For the final partial batch, we interpolate between measured batch sizes on logarithmic scales. The cost model also includes data setup.

For each comparison, with or without extrapolation, the convergence rates \(\alpha\) reported in Table~\ref{tab:rates} and Figs.~\ref{fig:convergence} and~\ref{fig:richardson} are fitted over a relative error window common to both methods and all asset counts. The upper endpoint is fixed at \(3\times10^{-4}\), while the lower endpoint is chosen to remain above the observed error floors of both methods. Let \(E^{\min}_{\mathrm{FS},n}\) denote the lowest screened FS-TT error and \(B^{\min}_{\mathrm{MC},n}\) the lowest screened relative MC bias for asset count \(n\). The lower endpoint is defined as
\begin{equation}
E_{\mathrm{lo}}
=
\max_{n\in\{2,3,4,5\}}
\left\{
1.25E^{\min}_{\mathrm{FS},n},
1.5B^{\min}_{\mathrm{MC},n}
\right\}.
\end{equation}
We call the coefficients \(1.25\) and \(1.5\) the margin factors of FS-TT and MC, respectively.
Without extrapolation, this gives the common fitting window
\([1.09\times10^{-4},3\times10^{-4}]\).
When extrapolation is available, the FS-TT floor is evaluated across single solves, RS and RST, while the GPU floor is evaluated across the four estimator types of Appendix~\ref{app:mc}. The resulting fitting window is
\([6.02\times10^{-5},3\times10^{-4}]\).

At 20 logarithmically spaced relative error targets within each window, we fit
\begin{equation}
\log t_{\mathrm{run}}=\mathrm{const}-\alpha^{-1}\log E
\end{equation}
by least squares to obtain the convergence rate \(\alpha\). These targets select between 5 and 9 distinct FS-TT configurations per asset count without extrapolation, and between 5 and 10 when extrapolation is available.

Table~\ref{tab:configs} lists the configurations used for the independent confirmation reported in Table~\ref{tab:confirmed}. These configurations and the MC path allocations are selected using development data and fixed before generating the independent reference and confirmation samples. The path allocations follow Appendix~\ref{app:mc} with the variance budget \(v_\star=0.98(\varepsilon_{\mathrm{abs}}^2-e_D^2)\), where \(\varepsilon_{\mathrm{abs}}\) and the planned bias bound \(e_D\) are evaluated on development data. The grids use the indicated stretch \(a\) and extend to at least \(|x|=1.2\). Each RS price combines the indicated grid pair at the same time-step count \(m\). Table~\ref{tab:paths} lists the MC path allocations by level.

The cold timings use 10 calls per method for each confirmation configuration. All warm and cold calls are timed serially, with separate random streams used for MC warm-up and confirmation. A timing block is accepted only if fixed baseline workloads for both devices, timed at its start and end, change by at most \(10\%\).

\begin{table}[htbp]
\centering
\caption{Pricing configurations fixed before independent confirmation.
All FS-TT configurations use the middle ordering of Eq.~\eqref{eq:middle}.
Here \(k\) denotes the spatial grid pair, \(a\) the grid stretch, \(m\) the FS-TT time-step count per month, \(\eta\) the rounding tolerance and \(m_0\) the base time level of the multilevel MC estimator, also expressed in steps per month.}
\label{tab:configs}
\begin{tabular}{rlrrrrcr}
\toprule
\(n\) & FS-TT & \(k\) & \(a\) & \(m\) & \(\eta\) & MC & \(m_0\) \\
\midrule
2 & RS & \((0,1)\) & 0.13 & 8 & \(10^{-5}\) & \(P^{(2)}_{8}\) & 8 \\
3 & RS & \((0,1)\) & 0.13 & 8 & \(10^{-5}\) & \(P_{32}\) & 8 \\
4 & RS & \((0,1)\) & 0.13 & 4 & \(10^{-5}\) & \(P^{(1)}_{8}\) & 8 \\
5 & RS & \((0,1)\) & 0.18 & 4 & \(10^{-5}\) & \(P^{(1)}_{32}\) & 8 \\
\bottomrule
\end{tabular}
\end{table}

\begin{table}[htbp]
\centering
\caption{MC sample allocations across time levels for the independent confirmation of the coupon leg.
The base column gives the number of Euler paths at eight nominal steps per month.
Each subsequent column gives the number of coupled fine--coarse path pairs used to estimate \(\Delta_m=P_m-P_{m/2}\) at the next finer level, \(m=16\), \(32\) and \(64\).
A dash indicates that the corresponding level is not used.}
\label{tab:paths}
\begin{tabular}{rrrrr}
\toprule
\(n\) & Base & First pair & Second pair & Third pair \\
\midrule
2 & \(838{,}549{,}504\) & \(64{,}700{,}416\) & \(155{,}697{,}152\) & \(\text{--}\) \\
3 & \(803{,}225{,}600\) & \(91{,}389{,}952\) & \(54{,}493{,}184\) & \(\text{--}\) \\
4 & \(1{,}503{,}019{,}008\) & \(311{,}050{,}240\) & \(\text{--}\) & \(\text{--}\) \\
5 & \(3{,}823{,}222{,}784\) & \(464{,}388{,}096\) & \(278{,}855{,}680\) & \(333{,}627{,}392\) \\
\bottomrule
\end{tabular}
\end{table}

\section{Knock-in put leg}
\label{app:ki}

For the put leg, paths that redeem before maturity contribute zero. A surviving path pays
\((1-u_{\min})\one_{\{u_{\min}<B_{\mathrm{KI}}\}}\)
per unit notional at the final payment date, where
\(u_{\min}=\min_i u_i(T_{12})\) and \(B_{\mathrm{KI}}=0.70\).
The knock-in condition is evaluated at maturity.

We construct the terminal TT from cell averages of the payoff, with the log price of each asset uniformly distributed over its grid cell \([x_\nu^-,x_\nu^+]\). Let \(x_{\mathrm{KI}}=\log B_{\mathrm{KI}}\), and let \(N_{\mathrm{KI}}\) be the number of cells with \(x_\nu^-<x_{\mathrm{KI}}\), which are the \(N_{\mathrm{KI}}\) lowest cells. The cell average depends on the cell indices only through the lowest occupied cell \(\underline\nu=\min_i\nu_i\) and the number \(\mu\) of assets in that cell, because every other asset lies above cell \(\underline\nu\). If \(x_{\underline\nu}^-\ge x_{\mathrm{KI}}\), the minimum lies above the knock-in level and the average vanishes, so all such cases form a single safe state. Otherwise, the minimum of the \(\mu\) log prices in cell \(\underline\nu\) has distribution function \(F_\mu(s)=1-\lambda(s)^\mu\), with \(\lambda(s)=(x_{\underline\nu}^+-s)/(x_{\underline\nu}^+-x_{\underline\nu}^-)\), and integration by parts gives the cell average
\begin{equation}
\psi(\underline\nu,\mu)=\bigl(1-e^{s^*}\bigr)F_\mu(s^*)+\int_{x_{\underline\nu}^-}^{s^*}e^sF_\mu(s)\,\mathrm{d}s,
\qquad s^*=\min(x_{\underline\nu}^+,x_{\mathrm{KI}}),
\end{equation}
which we evaluate with 40-point Gauss--Legendre quadrature.

Taking the assets in TT order, the state \((\underline\nu_i,\mu_i)\) of the first \(i\) assets follows from that of the first \(i-1\) assets and the cell \(\nu_i\): \(\underline\nu_i=\min(\underline\nu_{i-1},\nu_i)\), and \(\mu_i\) equals \(1\), \(\mu_{i-1}+1\) or \(\mu_{i-1}\) when \(\nu_i\) is below, equal to or above \(\underline\nu_{i-1}\), respectively. The unfolding of the terminal tensor at bond \(i\) therefore depends on the first \(i\) indices only through their state, which takes at most \(1+iN_{\mathrm{KI}}\) values, and on the remaining indices only through theirs. We compute the singular value decomposition of this small state matrix in the density-weighted norm of Eq.~\eqref{eq:weight} at maturity and truncate it with the per-bond budget of Section~\ref{sec:method} at tolerance \(\eta/10\). Each core maps the retained left singular functions of the first \(i-1\) assets, through the state transition for cell \(\nu_i\), onto those of the first \(i\) assets. The terminal TT is thus obtained directly in truncated form, without rounding sums of rank-one terms.

Between observation dates, we use the same backward propagation as for the coupon leg. At early knock-out dates, the continuation value is set to zero through the observation update \(V\leftarrow(1-I)\odot V\). To accommodate the non-vanishing payoff at low prices, we extend the grid down to at least \(x=-2.4\), while its upper end remains as for the coupon leg. At the lower boundary, the ghost value equals the value at the lowest node, which imposes a zero gradient in place of the zero ghost value used for the coupon leg.

The put-leg grid aligns both barriers with cell faces. Because the payoff is discontinuous at \(B_{\mathrm{KI}}\), the leading spatial error depends on the position of the knock-in barrier within its cell, and spatial Richardson extrapolation relies on this position being preserved under refinement. In the computational coordinate, the distances of the two barriers from the initial price have the ratio
\begin{equation}
\theta(a)=\frac{|g^{-1}(\log B_{\mathrm{KI}})|}{g^{-1}(\log B_{\mathrm{KO}})}
=\frac{\operatorname{arsinh}(|\log B_{\mathrm{KI}}|/a)}{\operatorname{arsinh}(\log B_{\mathrm{KO}}/a)}.
\label{eq:dualalign}
\end{equation}
The knock-out barrier lies \(k+1/2\) cells above the initial price, so the knock-in barrier lies \(\theta(a)(k+1/2)\) cells below it. When \(\theta(a)\) is an odd integer, this distance is a half-integer number of cells for every \(k\), and both barriers remain on shared cell faces under the threefold refinement \(k\mapsto3k+1\). Among the stretches with odd \(\theta(a)\), we take the one closest to \(a=0.15\), which gives \(\theta=25\) and \(a\approx0.1631\) for every asset count. This choice depends only on the two barrier levels and applies when all assets share the same barrier ratios and the spot prices equal the initial prices.

Dual alignment stabilises the leading spatial error. With eight time steps per month, \(\eta=10^{-5}\) and the middle ordering, the ratio of the successive price differences between the grids \(k=0\), \(1\) and \(4\) is \(10.3\) to \(10.4\) across two to five assets when only the knock-out barrier is aligned at \(a=0.15\), and \(8.75\) to \(8.97\) under dual alignment, close to the value of nine expected for a second-order error. The change between the RS prices on the pairs \(k=(0,1)\) and \(k=(1,4)\) correspondingly falls from between \(6.0\) and \(15.5\)~USD to between \(0.04\) and \(0.84\)~USD. This comparison involves no MC reference.

On the dual-aligned grid, the terminal cell averages agree with direct cell integration to within \(10^{-10}\) in absolute value. In single-observation, constant-volatility test cases with two, three and five assets, RST yields prices within a relative error of \(2\times10^{-8}\) of the semi-analytic reference on the grid pair \(k=(1,4)\), and within \(1.1\times10^{-6}\) on \(k=(0,1)\).

For the local volatility model, we independently confirm the put-leg prices at a relative error target of \(10^{-4}\), normalised by the put-leg reference price, using the same confirmation protocol and, with the adjustments described below, the same error-probability allocation as for the coupon leg. Configurations are selected using development data under two rules. The robust rule uses the screened error defined in Section~\ref{sec:benchmark}, whereas the oracle rule uses only the discrepancy of each configuration from the development reference. Both rules add a margin for the development and planned reference uncertainties, and neither uses the independent reference. All configurations were fixed before the independent reference and the confirmation samples were generated.

Since the speed comparison may favour either method, the speed-test budget of \(0.00125\) is split equally between the two directions. For two to four assets, both rules select the same configurations, so each of these asset counts requires a single speed test. For five assets, the two rules select the same FS-TT configuration and the same MC estimator with different path allocations. They therefore share one bias bound, but each rule requires its own variance bound and speed test, so we divide these budgets equally between the rules, giving \(0.000625\) to each variance bound and \(0.0003125\) to each direction of each speed test. The total error probability for each asset count thus remains \(0.0125\).

Both methods meet the prescribed error target at every asset count and under both selection rules (Table~\ref{tab:put}). The confirmed FS-TT error bounds amount to \(52\%\) to \(65\%\) of the tolerance, and all MC configurations pass the mean and variance consistency checks. For five assets under the robust rule, the variance statistic of the 30 independent MC runs is \(43.1\), within its acceptance range \([10.2,60.7]\). The empirical RMSE of these runs is USD \(13.17\), above the tolerance of USD \(12.49\), while the predicted standard deviation is USD \(10.97\). The accuracy claim rests on the RMSE bound of USD \(11.58\) in Table~\ref{tab:put}, which uses the larger reference sample and whose components are listed in Table~\ref{tab:mcbounds}.

FS-TT is faster than GPU MC at every asset count and under both rules. The warm speedups are \(38.1\), \(16.4\) and \(3.68\) for two, three and four assets, respectively, and \(1.26\) and \(1.19\) for five assets under the robust and oracle rules, with every confidence interval lying above one. With both barriers aligned, the coarsest grid pair \(k=(0,1)\) with eight time steps per month suffices at every asset count.

The speedup varies with the asset count mainly through the cost of MC\@. From two to five assets, the one-path standard deviation at the coarsest Euler level, normalised by the corresponding price, decreases from 3.0 to 1.5 for the put leg, whereas it increases from 1.4 to 2.9 for the coupon leg. At the same relative accuracy, MC therefore requires approximately five times as many paths for the put leg as for the coupon leg with two assets, and approximately 3.5 times fewer with five. The FS-TT runtimes of the two legs, by contrast, remain within a factor of two of each other at every asset count (Tables~\ref{tab:confirmed} and~\ref{tab:put}), because they depend on the grid and the TT ranks rather than on the sampling variance of the payoff.

\begin{figure}[htbp]
\centering
\includegraphics[width=0.9\linewidth]{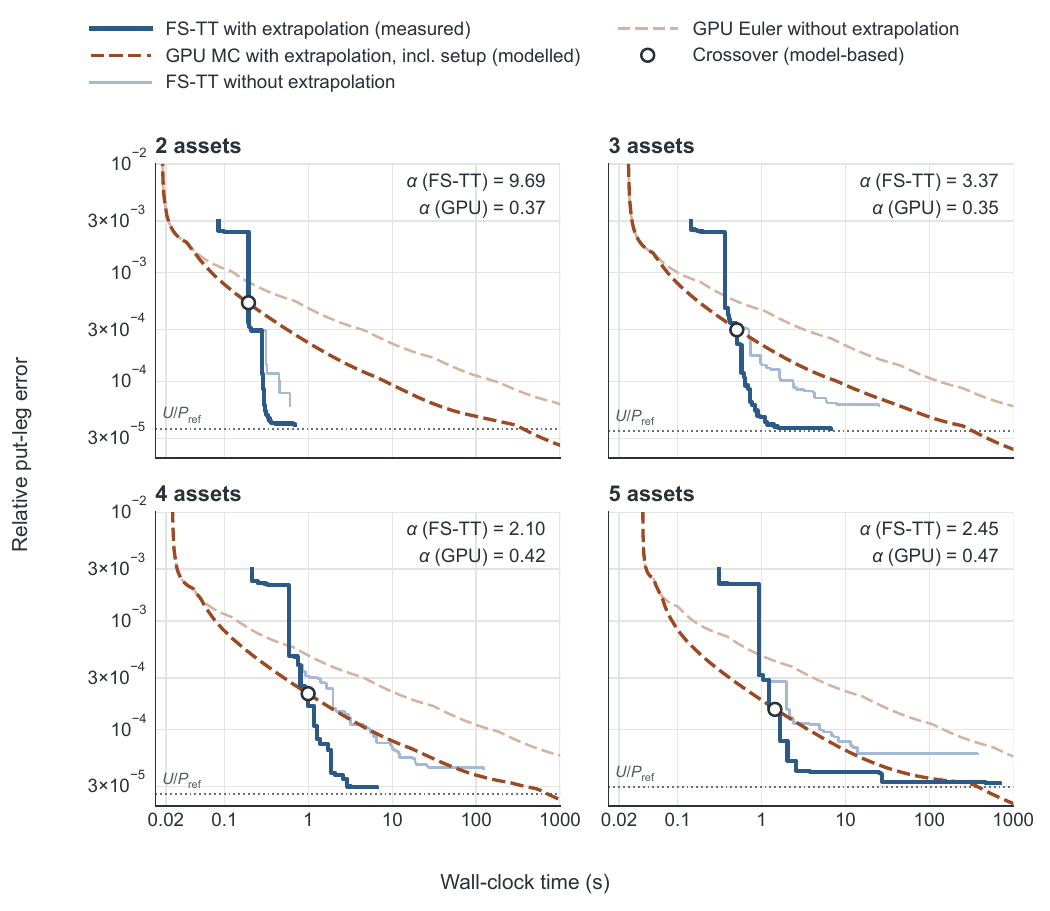}
\caption{Runtime required for the screened put-leg error to meet a relative error target, with and without extrapolation, on the dual-aligned grid.
Dark blue steps show the shortest eligible FS-TT runtime on one CPU core across single solves, RS and RST on the grid pairs \(k=(0,1)\) and \(k=(1,4)\).
Dark dashed curves show the shortest modelled GPU runtime, including data setup, across the four eligible estimator types.
Light curves show the corresponding comparisons without extrapolation.
Dotted grey lines mark the relative reference allowance \(U/P_{\mathrm{ref}}\) of Table~\ref{tab:ref}.
The convergence rates \(\alpha\) are fitted over the common window \([5.04\times10^{-5},3\times10^{-4}]\).
Open circles indicate the model-based crossovers below which FS-TT is faster at every tested target.}
\label{fig:put}
\end{figure}

Beyond this single target, FS-TT converges several times faster than GPU MC for the put leg at every asset count (Fig.~\ref{fig:put}). The curves are constructed as in Fig.~\ref{fig:richardson}, with the screened error measured against the reference of Table~\ref{tab:ref}. The FS-TT configurations cover both splitting orderings, the grid indices \(k\in\{0,\ldots,4\}\) on the dual-aligned grid, and the time-step counts and rounding tolerances of Appendix~\ref{app:config}, with RS and RST on the grid pairs \(k=(0,1)\) and \(k=(1,4)\). The GPU curves use the four estimator types of Appendix~\ref{app:mc}, with the level statistics of the put-leg reference and the batch runtimes measured for the put leg. Over the common fit window \([5.04\times10^{-5},3\times10^{-4}]\), constructed as in Appendix~\ref{app:config}, the fitted FS-TT convergence rates for two to five assets are \(9.69\), \(3.37\), \(2.10\) and \(2.45\), respectively, compared with \(0.37\), \(0.35\), \(0.42\) and \(0.47\) for GPU MC\@. The ratio of the fitted rates remains at least \(4.6\) when the upper endpoint is varied to \(2\times10^{-4}\) or \(4\times10^{-4}\) and when FS-TT is restricted to at least eight time steps per month, the coarsest level of the GPU estimators, and at least \(3.0\) when the fit uses asset-specific windows, whose lower endpoints lie closer to the FS-TT error floors.

The speedup therefore grows as the error target tightens. The model-based crossover brackets are \(5.2\)--\(5.4\), \(2.9\)--\(3.1\) and \(2.1\)--\(2.2\) for two to four assets, respectively, in units of \(10^{-4}\) relative error. For five assets, FS-TT is faster at every tested target below the crossover bracket of \(1.5\)--\(1.6\). Between \(1.6\) and \(1.8\), the modelled curves cross twice more, with runtimes that differ by less than \(10\%\). At a relative error target of \(10^{-4}\), the FS-TT runtimes for two to five assets are \(0.29\), \(0.63\), \(1.26\) and \(1.67\)~s, respectively, compared with modelled GPU runtimes of \(8.3\), \(8.1\), \(5.3\) and \(3.6\)~s. The corresponding model-based speedups of \(29\), \(13\), \(4.2\) and \(2.2\) increase to \(74\), \(35\), \(8.6\) and \(4.0\) at a target of \(7\times10^{-5}\), and to \(244\), \(91\), \(21\) and \(8.1\) at \(5\times10^{-5}\). The speedups at \(10^{-4}\) are comparable with the confirmed ratios in Table~\ref{tab:put}, whose configurations additionally carry the selection margins for the reference uncertainties.

Richardson extrapolation lowers the FS-TT error floor of the put leg as it does for the coupon leg. Across the tested asset counts, the lowest screened errors decrease from \((4.4\text{--}6.1)\times10^{-5}\) to \((3.0\text{--}4.0)\times10^{-5}\), no more than \(16\%\) above the reference allowance \(U/P_{\mathrm{ref}}\) of \((2.6\text{--}3.7)\times10^{-5}\). For five assets, the finer grid pair \(k=(1,4)\) lowers the floor from \(4.0\times10^{-5}\) to \(3.2\times10^{-5}\), which is \(8\%\) above the allowance.

For Fig.~\ref{fig:put}, \(1{,}671\) component solves were timed under the protocol of the coupon-leg curves. For 23 extrapolated configurations timed as complete pricing calls, the measured runtimes ranged from \(0.981\) to \(1.017\) times the sums of the runtimes of their component solves.

\begin{table}[htbp]
\centering
\caption{Independent confirmation of the knock-in put leg
at a relative error target of \(10^{-4}\).
Prices, absolute tolerances and error bounds are expressed
in USD for the same notional as the coupon leg.
The absolute tolerance is
\(\varepsilon_{\mathrm{abs}}=10^{-4}P_{\mathrm{ref}}\).
All FS-TT configurations use RS on the dual-aligned grid pair
\(k=(0,1)\) with \(a\approx0.1631\), \(m=8\) and \(\eta=10^{-5}\),
with the outside ordering for three assets and the middle
ordering for the remaining asset counts.
MC uses the multilevel estimators \(P^{(1)}_{16}\) for two and
three assets and \(P^{(1)}_{8}\) for four and five assets.
Times are warm medians, while runtime ratios are computed
from geometric mean runtimes and therefore differ slightly
from ratios of the medians.
The confidence intervals for the runtime ratios use an
error probability in each tail of \(0.000625\) for two to
four assets and \(0.0003125\) for five assets.}
\label{tab:put}
\footnotesize
\setlength{\tabcolsep}{4pt}
\begin{tabular}{rlrrrrrrrl}
\toprule
 & & & & \multicolumn{2}{c}{Error bound} & \multicolumn{2}{c}{Time (s)} & & \\
\(n\) & Rule & \(P_{\mathrm{ref}}\) & \(\varepsilon_{\mathrm{abs}}\) & FS-TT & MC RMSE & FS-TT & MC & MC/FS-TT & Interval \\
\midrule
2 & Both & 40365.96 & 4.04 & 2.48 & 3.59 & 0.301 & 11.459 & 38.1 & [37.91, 38.23] \\
3 & Both & 69122.26 & 6.91 & 3.74 & 5.90 & 0.836 & 13.755 & 16.4 & [16.35, 16.52] \\
4 & Both & 82204.69 & 8.22 & 5.31 & 7.73 & 1.699 & 6.281 & 3.68 & [3.63, 3.73] \\
5 & Robust & 124936.70 & 12.49 & 6.46 & 11.58 & 3.476 & 4.415 & 1.26 & [1.23, 1.29] \\
5 & Oracle & 124936.70 & 12.49 & 6.46 & 11.90 & 3.476 & 4.144 & 1.19 & [1.16, 1.22] \\
\bottomrule
\end{tabular}
\end{table}

\section{Greeks benchmark}
\label{app:greeks}

The benchmark of Section~\ref{sec:greeks} uses the coupon leg and the market inputs of Appendix~\ref{app:model}. Each volatility column is the cubic spline with not-a-knot end conditions through the 20 tabulated price-ratio nodes, held constant beyond the outermost nodes, and both methods use this surface. On the aligned grids \(k=0\), \(1\) and \(4\) with \(a=0.15\), 64 time steps per month, \(\eta=10^{-9}\) and the middle ordering, successive differences of the cash Greeks give spatial orders of \(1.95\) to \(2.06\) across the three classes and two to five assets. For two and three assets on the \(k=1\) grid, each doubling from 4 to 32 time steps per month reduces the difference of the Gammas from the 128-step solution by a factor of \(4.4\) to \(4.9\), close to the factor of four expected at second order.

\emph{Reference.} The reference value \(g_i^{\mathrm{ref}}\) of Greek \(i\) is the RS value on the grid pair \(k=(1,4)\) with \(a=0.15\), 64 time steps per month, \(\eta=10^{-9}\) and the middle ordering. Its allowance \(U_i\) is the largest change observed when the number of time steps is halved, the rounding tolerance is relaxed to \(10^{-8}\) or the outside ordering is used. From the variances of a pilot run on the linearly interpolated surface of Section~\ref{sec:model}, we estimate that an MC reference with a standard error of \(12\%\) of the target would require more than 150 GPU hours at a Gamma target of \(3\times10^{-3}\) and more than \(1{,}500\) at \(10^{-3}\), summed over the four asset counts. An independent MC estimate instead validates the reference. It uses the combination \(P^{(1)}_{512}\) of the estimator described below, with about 17 GPU hours of simulation, and agrees with every component of the reference to within \(2.4\) standard errors (Table~\ref{tab:greeksref}). The allowances \(U_i\) are at most \(2.3\times10^{-4}\) of the class maximum and set the resolution of the FS-TT errors at targets below the MC standard errors in Table~\ref{tab:greeksref}.

\begin{table}[htbp]
\centering
\caption{Reference values and MC validation of the cash Greeks. The third column gives the largest absolute reference component of each class in USD. The allowance \(U\) and the MC standard error (SE) are the largest values in the class, normalised by the class maximum. The last column gives the largest absolute difference between the MC estimate and the reference in units of the standard error of the component.}
\label{tab:greeksref}
\begin{tabular}{rlrrrr}
\toprule
\(n\) & Class & Class maximum & \(U\) & MC SE & Largest difference \\
\midrule
2 & Delta & \(7{,}199\) & \(2.1\times10^{-6}\) & \(5.3\times10^{-4}\) & 1.07 \\
 & Gamma & \(35{,}793\) & \(7.7\times10^{-5}\) & \(3.3\times10^{-3}\) & 1.17 \\
 & Cross Gamma & \(215{,}278\) & \(7.1\times10^{-6}\) & \(3.8\times10^{-4}\) & 0.62 \\
3 & Delta & \(1{,}304\) & \(8.9\times10^{-5}\) & \(9.8\times10^{-4}\) & 0.41 \\
 & Gamma & \(11{,}434\) & \(2.2\times10^{-4}\) & \(3.3\times10^{-3}\) & 1.02 \\
 & Cross Gamma & \(88{,}861\) & \(6.0\times10^{-6}\) & \(2.9\times10^{-4}\) & 2.03 \\
4 & Delta & \(3{,}865\) & \(3.3\times10^{-5}\) & \(3.6\times10^{-4}\) & 0.76 \\
 & Gamma & \(15{,}464\) & \(9.4\times10^{-5}\) & \(3.1\times10^{-3}\) & 1.14 \\
 & Cross Gamma & \(52{,}601\) & \(1.7\times10^{-5}\) & \(5.6\times10^{-4}\) & 2.35 \\
5 & Delta & \(10{,}628\) & \(1.1\times10^{-6}\) & \(2.0\times10^{-4}\) & 1.44 \\
 & Gamma & \(30{,}275\) & \(2.2\times10^{-5}\) & \(3.0\times10^{-3}\) & 1.48 \\
 & Cross Gamma & \(13{,}868\) & \(2.4\times10^{-5}\) & \(4.1\times10^{-3}\) & 2.26 \\
\bottomrule
\end{tabular}
\end{table}

\emph{MC estimator.} We construct the stochastic weights of Section~\ref{sec:greeks} on the Euler chain. Let step \(k\) have length \(\Delta t_k\) and correlated standard normal increments \(\bm\zeta_k\) with correlation matrix \(C\), and let \(\sigma_{i,k}\) and \(\sigma'_{i,k}\) denote the volatility of asset \(i\) and its log-price derivative at the start of the step. The derivative of the log price of asset \(i\) with respect to its value at the start of a time window follows
\begin{equation}
Y_{i,k+1}=Y_{i,k}\bigl(1-\sigma_{i,k}\sigma'_{i,k}\Delta t_k+\sigma'_{i,k}\sqrt{\Delta t_k}\,\zeta_{i,k}\bigr),
\end{equation}
with initial value one, and a window of length \(T_{\mathrm w}\) has the weight
\begin{equation}
W_i=\sum_k\frac{\Delta t_k}{T_{\mathrm w}}\left[\frac{Y_{i,k+1}\,(C^{-1}\bm\zeta_k)_i}{\sigma_{i,k}\sqrt{\Delta t_k}}-\frac{Y_{i,k}\,\sigma'_{i,k}}{\sigma_{i,k}}\right].
\end{equation}
Let \(H\) denote the discounted payoff per unit notional less a fixed constant that reduces the variance. With the first month as the window, \(\partial_iV=\E[HW_i]\) for the Euler chain. For second derivatives, the first month is divided into two halves with weights \(W_i^{(1)}\) and \(W_i^{(2)}\), and \(Y_i\) is evaluated at the end of the first half,
\begin{align}
\partial_{ii}V&=\E\bigl[H\bigl(W_i^{(1)}W_i^{(2)}Y_i+\partial_{x_i}W_i^{(1)}\bigr)\bigr],\\
\partial_{ij}V&=\tfrac12\E\bigl[H\bigl(W_i^{(1)}W_j^{(2)}Y_j+W_j^{(1)}W_i^{(2)}Y_i\bigr)\bigr]\qquad(i\ne j).
\end{align}
The derivative \(\partial_{x_i}W_i^{(1)}\) is approximated by a central difference with common random numbers and step \(0.01\) in the starting log price, for which the volatility of the first step is linearised in the starting point. An optional correction term, estimated with step \(0.005\) on the two coarsest time grids, removes the leading error of this difference. Each sample averages an antithetic pair of paths, and one set of paths delivers all Greeks.

The estimator is implemented in fused Triton kernels at \(m=8\cdot2^\ell\) steps per month for \(\ell=0,\ldots,7\). For each target, the GPU curve takes the fastest among the single-grid estimators of \(P_m\), their multilevel counterparts and the multilevel estimators of \(P^{(1)}_m\) with \(m\le256\), each with and without the correction term. The bias of each estimator follows from its coefficient differences to \(P^{(1)}_{512}\) with the correction term, as in Appendix~\ref{app:ref}, and is screened by taking the largest absolute value over all finer levels of the same type. No statistical margin or reference allowance is added to this bias, a choice that favours MC\@. An MC configuration meets a target if the RMSE of every component in the class is at most the target multiplied by the class maximum. Samples are allocated across levels as in Appendix~\ref{app:mc}, with batches of up to \(2^{24}\) samples assigned their measured runtimes. The measured variance of the level differences scales as \(\Delta t^{0.49}\) to \(\Delta t^{0.51}\) across all classes and asset counts.

\emph{FS-TT configurations.} The FS-TT families, time-step counts and grids are those of Appendix~\ref{app:config}, with rounding tolerances from \(10^{-4}\) to \(10^{-7}\) and with the anchors at \(\eta=10^{-9}\) and \(10^{-8}\) in place of \(10^{-8}\) and \(10^{-7}\). The candidates comprise single solves and RS on the grid pairs \(k=(0,1)\) and \(k=(1,4)\). The screened error of a class \(\mathcal G\) applies the refinement screen of Section~\ref{sec:benchmark} to each component,
\begin{equation}
E_{\mathrm{FS}}^{\mathcal G}(\kappa)=\frac{\max_{i\in\mathcal G}\left[U_i+\max\left\{F_i,\ \max_{\kappa'\in\mathcal F(\kappa)}|g_i(\kappa')-g_i^{\mathrm{ref}}|\right\}\right]}{\max_{i\in\mathcal G}|g_i^{\mathrm{ref}}|},
\end{equation}
where \(F_i\) is the family floor of component \(i\). Each FS-TT runtime is the median of three warm calls, measured for \(2{,}909\) component solves, and includes grid and propagator construction and the read-out of the price and all Greeks. For 12 RS configurations timed as complete calls, the measured runtimes ranged from \(0.949\) to \(1.003\) times the sum of the component runtimes.

\emph{Fit windows and sensitivity.} The rates in Table~\ref{tab:greeks} are fitted as in Appendix~\ref{app:config}, at 20 logarithmically spaced targets. The upper endpoint is \(3\times10^{-3}\) for Delta and \(10^{-2}\) for Gamma and cross Gamma. The lower endpoint is the largest of \(1.25\) times the lowest screened FS-TT error, \(1.5\) times the lowest screened MC bias and the tightest target considered, which is \(10^{-4}\) for Delta and \(3\times10^{-4}\) for the second-order Greeks. Since the lowest MC bias for a given class varies by up to about a factor of ten between asset counts, each asset count has its own window (Table~\ref{tab:greekstimes}). The windows contain between 4 and 12 distinct FS-TT configurations. The ratio of the FS-TT rate to the MC rate remains at least \(2.4\) when a common window is used for all asset counts, and at least \(3.1\) when the upper endpoint is multiplied or divided by \(1.5\) or when the MC setup is excluded.

\begin{table}[htbp]
\centering
\caption{Fit windows and runtimes for the cash Greeks at three relative error targets, in seconds. FS-TT runtimes are measured on one CPU core and MC runtimes are modelled from measured GPU batch costs, including setup. A dash marks a target below the lowest screened MC bias at up to \(1{,}024\) time steps per month.}
\label{tab:greekstimes}
\begin{tabular}{rlcrrrrrr}
\toprule
 & & & \multicolumn{2}{c}{\(10^{-2}\)} & \multicolumn{2}{c}{\(3\times10^{-3}\)} & \multicolumn{2}{c}{\(10^{-3}\)} \\
\(n\) & Class & Fit window & FS-TT & MC & FS-TT & MC & FS-TT & MC \\
\midrule
2 & Delta & \([2.68\times10^{-4},3\times10^{-3}]\) & 0.16 & \(0.78\) & 0.16 & \(1.20\) & 0.23 & \(4.55\) \\
 & Gamma & \([1.75\times10^{-3},10^{-2}]\) & 0.17 & \(2.18\) & 0.25 & \(21.2\) & 0.28 & -- \\
 & Cross Gamma & \([3\times10^{-4},10^{-2}]\) & 0.08 & \(0.75\) & 0.16 & \(0.89\) & 0.16 & \(3.01\) \\
3 & Delta & \([5.79\times10^{-4},3\times10^{-3}]\) & 0.35 & \(3.35\) & 0.52 & \(27.7\) & 0.71 & \(316\) \\
 & Gamma & \([2.14\times10^{-3},10^{-2}]\) & 0.52 & \(31.8\) & 0.93 & \(1{,}970\) & 2.19 & -- \\
 & Cross Gamma & \([3\times10^{-4},10^{-2}]\) & 0.27 & \(1.03\) & 0.30 & \(3.59\) & 0.44 & \(27.9\) \\
4 & Delta & \([1.69\times10^{-4},3\times10^{-3}]\) & 0.41 & \(1.35\) & 0.52 & \(5.91\) & 1.15 & \(46.9\) \\
 & Gamma & \([1.21\times10^{-3},10^{-2}]\) & 1.13 & \(37.1\) & 2.06 & \(667\) & 11.58 & \(47{,}400\) \\
 & Cross Gamma & \([3\times10^{-4},10^{-2}]\) & 0.41 & \(1.70\) & 0.80 & \(14.2\) & 1.83 & \(202\) \\
5 & Delta & \([10^{-4},3\times10^{-3}]\) & 0.32 & \(1.05\) & 0.82 & \(1.25\) & 0.82 & \(3.22\) \\
 & Gamma & \([6.18\times10^{-4},10^{-2}]\) & 0.82 & \(18.9\) & 1.71 & \(228\) & 7.60 & \(18{,}700\) \\
 & Cross Gamma & \([9.98\times10^{-4},10^{-2}]\) & 0.82 & \(32.3\) & 1.71 & \(923\) & 9.36 & \(57{,}300\) \\
\bottomrule
\end{tabular}
\end{table}

The MC setup consists of the lookup tables for the volatility and its derivative and the kernel data, which take \(0.69\) to \(0.95\)~s, together with the time-step tables of the levels in use. It dominates the MC runtime at loose targets when the sampling variance is small, and it raises the fitted MC rate for cross Gamma with two assets to \(0.69\), compared with \(0.39\) when setup is excluded. Without setup, the twelve fitted MC rates range from \(0.25\) to \(0.40\).

\emph{Confirmation.} The three targets of Table~\ref{tab:greeksconfirmed} lie within the fit windows of all asset counts. For each class and asset count, the FS-TT configuration is the fastest formally timed one that meets the target, and the MC configuration is the estimator with the shortest modelled runtime (Table~\ref{tab:greeksconfigs}). The FS-TT configurations were fixed before the confirmation reference was generated, and the MC configurations and their sample allocations before the confirmation samples were drawn. The confirmation reference is the RS value on the grid pair \(k=(1,4)\) with \(a=0.14\), 96 time steps per month, \(\eta=10^{-9}\) and the middle ordering. Its allowance is constructed in the same way as \(U_i\), from solves with 48 time steps per month, with \(\eta=10^{-8}\) and with the outside ordering, and is at most \(9.2\times10^{-5}\) of the class maximum. The two references differ by at most \(3.7\times10^{-5}\) of the class maximum, and every component agrees to within the sum of the two allowances.

An FS-TT configuration passes if, for every component of the class, the absolute difference from the confirmation reference plus the allowance is at most the target multiplied by the class maximum. Each MC configuration is run ten times with independent random streams. The mean over the runs must agree with the confirmation reference to within the sum of the modelled bias, the allowance and a normal quantile of its standard error, and the sample variance must lie within the two-sided \(\chi^2\) interval with nine degrees of freedom around the modelled variance. Each class forms a confirmation family with an error budget of 5\%, divided equally among the four asset counts. The \(1.25\%\) for each asset count is allocated as \(0.5\%\) to the mean check and \(0.25\%\) to the variance check, each with a Bonferroni correction over the components, and \(0.5\%\) to the two-sided speed test. The speedups and their bounds follow Section~\ref{sec:benchmark} with ten warm calls per method.

The measured median MC runtimes are \(0.97\) to \(1.06\) times the modelled ones, which supports the GPU cost model behind Fig.~\ref{fig:greeks}. The empirical MC RMSE over the ten runs is \(0.57\) to \(1.33\) times the target (Table~\ref{tab:greeksconfigs}), consistent with the modelled accuracy.

\begin{table}[htbp]
\centering
\caption{Configurations fixed before the confirmation of the cash Greeks. All FS-TT grids use the stretch \(a=0.13\). Here \(k\) denotes the grid index or the RS grid pair, \(m\) the FS-TT time-step count per month and \(\eta\) the rounding tolerance. The MC estimators are labelled by the expectation they target, without the correction term in all cases: the Euler expectation \(P_m\) on a single time grid, or the combination \(P^{(1)}_{8}=P_8+2\Delta_{16}\) by multilevel sampling from the base level \(m_0=8\). Samples are antithetic pairs in millions, summed over all levels. The last column gives the empirical MC RMSE over ten runs divided by the target.}
\label{tab:greeksconfigs}
\footnotesize
\setlength{\tabcolsep}{4pt}
\begin{tabular}{lrllcrclcrr}
\toprule
 & & \multicolumn{5}{c}{FS-TT} & \multicolumn{4}{c}{MC} \\
Class & \(n\) & Ordering & Type & \(k\) & \(m\) & \(\eta\) & Type & Estimand & Samples & RMSE \\
\midrule
Delta & 2 & Middle & Single & \(1\) & 4 & \(10^{-4}\) & Multilevel & \(P^{(1)}_{8}\) & 41.8 & 1.13 \\
 & 3 & Middle & RS & \((0,1)\) & 8 & \(10^{-5}\) & Multilevel & \(P^{(1)}_{8}\) & \(1{,}605\) & 0.97 \\
 & 4 & Outside & Single & \(1\) & 8 & \(10^{-4}\) & Multilevel & \(P^{(1)}_{8}\) & 241 & 1.16 \\
 & 5 & Middle & Single & \(1\) & 4 & \(10^{-4}\) & Single grid & \(P_{8}\) & 9.57 & 0.99 \\
Gamma & 2 & Middle & RS & \((0,1)\) & 8 & \(10^{-4}\) & Multilevel & \(P^{(1)}_{8}\) & 309 & 0.59 \\
 & 3 & Outside & RS & \((0,1)\) & 10 & \(10^{-5}\) & Multilevel & \(P^{(1)}_{8}\) & \(3{,}842\) & 0.57 \\
 & 4 & Middle & RS & \((0,1)\) & 6 & \(10^{-5}\) & Multilevel & \(P^{(1)}_{8}\) & \(3{,}610\) & 0.93 \\
 & 5 & Outside & Single & \(1\) & 4 & \(10^{-4}\) & Multilevel & \(P^{(1)}_{8}\) & 913 & 0.75 \\
Cross Gamma & 2 & Middle & Single & \(1\) & 4 & \(10^{-4}\) & Single grid & \(P_{16}\) & 4.15 & 1.33 \\
 & 3 & Middle & Single & \(1\) & 4 & \(10^{-5}\) & Single grid & \(P_{16}\) & 36.0 & 1.24 \\
 & 4 & Middle & Single & \(1\) & 4 & \(10^{-5}\) & Multilevel & \(P^{(1)}_{8}\) & 217 & 1.09 \\
 & 5 & Middle & Single & \(1\) & 4 & \(10^{-5}\) & Multilevel & \(P^{(1)}_{8}\) & \(3{,}374\) & 1.11 \\
\bottomrule
\end{tabular}
\end{table}

\clearpage
\bibliographystyle{unsrtnat}
\bibliography{MyLibrary}
\end{document}